\documentclass[a4paper,UKenglish,cleveref, autoref, thm-restate]{lipics-v2021}
\usepackage{refcount}
\usepackage{amssymb}
\usepackage{dsfont}
\usepackage{prelude}
\usepackage{macros}
\usepackage{mathpartir}
\usepackage{makecell}

\EventEditors{Claudia Faggian and Joost-Pieter Katoen}
\EventNoEds{2}
\EventLongTitle{41st Annual Symposium on Logic in Computer Science (LICS 2026)}
\EventShortTitle{LICS 2026}
\EventAcronym{LICS}
\EventYear{2026}
\EventDate{July 20--23, 2026}
\EventLocation{Lisbon, Portugal}
\EventLogo{}
\SeriesVolume{380}
\ArticleNo{75}

\title{Oracles Just for Fan}
\subtitle{A Robust Computational Interpretation of the Fan Theorem}
\authorrunning{Leclercq, Miquey}
\Copyright{Leclercq and Miquey} 
\author{Titouan Leclercq}{Aix Marseille Université, CNRS, I2M, Marseille, France}{titouan.leclercq@univ-amu.fr	}{0009-0008-4423-442X}{}
\author{\'{E}tienne Miquey}{Aix Marseille Université, CNRS, I2M, Marseille, France}{etienne.miquey@univ-amu.fr	}{0000-0002-5987-6547}{}

\hideLIPIcs

\funding{This work was supported by the ANR-23-CE48-0016 CHoICE project.}
\acknowledgements{}
\nolinenumbers

\begin{document}

\maketitle

\begin{abstract}
 Friedman-Simpson’s original program of reverse mathematics,
as is also the case for most of standard mathematics,
has been developed in classical subsystems of second-order
arithmetic. As such, (classical) reverse mathematics
presents various limitations from a constructive point of view,
since for instance it is unable to distinguish between
a statement and its contrapositive (e.g. dependent choice and
the bar induction principles).
The case of (Weak) Kőnig's Lemma (WKL) and Fan Theorem (FT)
is particularly interesting in that regard:
while WKL is well-known to imply FT, and if constructivists like
Brouwer rejected the former while admitting the latter,
the converse implication has not been much studied for years.
It is only recently that a growing enthusiasm for constructive reverse
mathematics pushed towards a finer-grained analysis of the connection
between such principles.

In addition to intuitionistic reverse mathematics, the realizability approach to logical principles adds a computational meaning to purely logical statements. We follow this path to investigate the computational meaning of Brouwer's Fan Theorem: building on recent work by Lubarsky and Rathjen, we first construct a realizability interpretation of higher-order logic validating FT while refuting WKL. This interpretation relies on a $\lambda$-calculus extended with oracles while preserving a notion of continuity for realizers.

We then push this approach a step further to show the robustness of this realizability interpretation by identifying, in the abstract and general setting of evidenced frames, sufficient computational conditions entailing FT.
\end{abstract}

\section{Introduction}

The program of reverse mathematics, first initiated by Friedman in the 70s,
aims at answering questions of the form: ``\emph{what are the minimal axioms necessary to derive the theorem $\varphi$?}''.
To do so, formulas are classified via their logical equivalence classes over the ambient theory $\T$, which has then to be chosen carefully.
Indeed, $\T$ has to be expressive enough for usual mathematical statements to have meaning, while a theory too strong would identify all the provable formulas. Classical reverse mathematics has now identified a well-established hierarchy of subsystems of second-order arithmetic serving this purpose~\cite{Simpson09}, but the literature in constructive reverse mathematics is much more recent and the situation is more complex: several principles compatible with theories used in constructive mathematics lead to logical inconsistencies when added together (\emph{e.g.}, Church’s thesis and the law of excluded-middle).

Among the various limitations that classical reverse mathematics presents
from a constructive point of view, one is that it is intrinsically
bound to classify theorems that are compatible with classical logic (which is not the case for all intuitionistic theorems), and is unable to distinguish between a statement and its contrapositive.
More recently, Ishihara advocated for a constructive approach to reverse
mathematics to overcome such limitations~\cite{Ishihara06}, but with
purely logical considerations, without paying attention to the computational counterpart of constructive results.
It is only during the last few years that works in that direction have been developed, especially around Gödel's completeness theorem for first-order logic~\cite{HerIli25,ForKirWeh21}.
We advocate for a generalization of this approach, which has shown to be very conducive over the past few years~\cite{KirZen25,CohEtAl24,HerKir24,Bauer22}.

In a recent paper, Brede \& Herbelin put forward a generalized variant of the dependent choice $\GDC_{ABT}$, and its contrapositive bar induction principle $\GBI_{ABT}$, expressed in terms of trees~\cite{BreHer21}.

Different instantiations of the parameters $A$, $B$, $T$, which refer to the objects to which they apply, allow to capture
a structured hierarchy of choice principles, ranging from Weak K\"onig's Lemma
(when $A$ is the type $\bN$ of natural numbers and $B$ is the type $\mathbb{B}$ of Booleans)
to the Axiom of Choice
(when $T$ is a filter induced by the considered relation), together with their contrapositive.
Following the recent advances in constructive reverse mathematics, we suggest to consider these principles with a computational point of view, and especially the question:
\begin{center}
 ``\emph{What is the computational content of each of these principles?}''
\end{center}

Addressing such a question raises several difficulties.
First and foremost, we need to understand how to relate advanced logical principles with computational features.
To that end, we rely on realizability interpretations, and especially on the recent literature in lines with Krivine approach which unveiled that adding programming instructions to a programming language can lead to interpreting new reasoning principles~\cite{Griffin90,Krivine04,Miquel11,Miquey18a,Geoffroy18,CohFarTat19,Blot22}

Besides, we need to figure out what it means to  capture \emph{exactly} the computational content of a logical principle. We believe that a satisfying answer to that question should address the three following points.

\begin{enumerate}[(I)]
\item Is the computational content exhibited enough? It should be the fact that the expected principle is validated not because of some implicit restrictions, but in a setting that is also compatible with further computational extensions.
For instance, the Axiom of Choice is trivially valid in a setting with strong existentials (such as Martin-Löf Type Theory or intuitionistic realizability interpretations based on a purely functional language) but this is due to the implicit restrictions that a realizer of $A\to B$ is necessarily a function. This does not extend to extension with effects, allowing for a coin flip is enough to refute it~\cite{CohFarTat19}. In contrast, several works show how Countable Choice can be validated using memoization techniques in presence of effects~\cite{BerBezCoq98,Herbelin12,Miquey18a,CohFarTat19}.

\item How can we know that the computational features we consider are not too strong? For instance, it is clear that if memoization techniques allow to validate Countable Choice in presence of classical logic, such settings will also entail \Konig's Lemma and the Fan Theorem. We therefore suggest to look for realizability models providing separation results: \emph{e.g.}, to capture the exact computational content of Countable Choice, one should aim for a model refuting Dependent Choice. As the computational content does not, by itself, give a separation result, we want the following statement to hold for a computational content (a) to characterize the logical principle (b):
\begin{center}
\emph{`` there exists a model exhibiting (a) and separating (b) from its stronger variants''}
\end{center}
which, in the present case, means that we search for a model separating $\FT$ from $\WKL$.

\item We should aim to offer robust interpretations, \emph{i.e.} to ensure that the validity of the interpretation is only a consequence of the studied computational features (say, memoization) and not peculiar to specificities of the underlying language of realizers (say, some $\lambda$-calculus). To that end, we suggest relying on \emph{evidenced frames}~\cite{CohMiqTat21}, which provide an algebraic representation of realizability models and allow us to express robust statements such as:
\emph{``any computational system providing an implementation of \emph{(a)} will induce an evidenced frame validating \emph{(b)}}''. In particular, Cohen \emph{et al.} proved that memoization techniques (a) in any of a variety of computational systems would yield a realizability model of Countable Choice (b)~\cite{CohFarTat19,CohMiqTat21}, which is a stronger result than the definition of a specific model of the same axiom in ~\cite{Herbelin12,Miquey18a} based on an ad-hoc variant of the $\lambda$-calculus with some implementation of memoization.
\end{enumerate}

\paragraph*{The computational content of the Fan Theorem}

In this paper, we focus on the lowest principle of Brede-Herbelin hierarchy, namely Brouwer's Fan Theorem (\FT). Considering trees as prefix-closed sets of lists of booleans, let $C$ be a set whose complement is a tree (hence, a set closed under list extension).

$C$ is said to be \emph{barred} if it contains a finite prefix $\restr \alpha n$ of any infinite sequence 
$\alpha\in\bB^\bN$. It is \emph{uniformly barred} if there exists a natural number $n$ such that for any

$\alpha\in\bB^\bN$, $\restr\alpha n\in C$.
The Fan Theorem states that if such a set is barred, then it is uniformly barred. This can be understood as the contrapositive of Weak \Konig's Lemma (\WKL), which states that if a tree is infinite then it contains an infinite path.

In particular, \WKL entails $\FT$.
As explained, constructive reverse mathematics is much more subtle than classical mathematics, which explains that even though a principle such as Brouwer's continuity principle was first stated more than a century ago~\cite{Brouwer1919}, continuity principles and their consequences, in particular $\FT$, are still actively studied in constructive settings~\cite{VanAttenVanDalen2002,VeldmanBrouwer2022,BergerDecomposition2009,FujiwaraExtensionEquivalenceBrouwers2022,FujiwaraChoicePrinciplesCharacterizing2025,BaiEtAl25,CohRah23}.

\paragraph*{Contributions of this paper}
In this work, we provide a computational interpretation of the Fan Theorem in line with our manifesto. To this end, we construct a realizability model that validates \FT while refuting \WKL, and we subsequently show that the induced interpretation is itself robust.
Our construction is inspired by the work of Lubarsky and Rathjen~\cite{LubRat13}, who sketch a model combining Kripke semantics with realizability. Their approach relies on a sequence of reals of strictly increasing Turing degrees assigned to the worlds, which serve as oracles; at each world, the computable functions relative to the corresponding oracle are used to define a PCA-based realizability model.

To unveil a robust computational content of the Fan Theorem, we proceed as follows. First, in \Cref{s:HOL}, we introduce a computationally meaningful syntax for logical statements about trees, designed to better capture the computational behavior of realizers. In \Cref{s:realizability}, we then define a realizability interpretation based on a $\lambda$-calculus extended with oracles, in the spirit of Goodman's relativized realizability~\cite{Goodman1978}. In \Cref{s:FT}, we establish a continuity property of this system and use it to exhibit a simple $\lambda$-term realizing \FT. We also show that our model refutes \WKL, thereby obtaining a separation result.

In a second phase, presented in \Cref{s:robust}, we isolate the key computational features of our construction—namely, continuity of realizers, strong existential quantification, and unbounded search. Using the notion of evidenced frames, we then prove a robust version of the validity of \FT, showing that any computational system exhibiting these same features yields a valid interpretation of the Fan Theorem

\newcommand{\ZFC}{ZFC}
\newcommand{\ZF}{ZF}
\newcommand{\RCAO}{RCA0}
\newcommand{\RCA}{RCA}
\newcommand{\double}{double}
\newcommand{\intt}{int}

\section{A computably relevant syntax for trees}
\label{s:HOL}

The model we construct is based on higher-order logic (HOL). This is a multi-sorted logic with a sort $\Prop$ denoting the set of propositions (hence the higher-order qualification).
The choice of HOL as our syntax is mainly motivated by its expressiveness. In HOL, it is possible to easily talk about predicates on sets over a given sort $S$, by the sort $S \to \Prop$.

In realizability models, universal quantifications are usually interpreted as intersections without computational content, for instance having truth values of first-order universal quantifications satisfying $|\forall x,\varphi(x)|=\bigcap_{n\in\bN}|\varphi(n)|$. In particular, a realizer in $|\forall x,\varphi(x)|$ should realize $\varphi(n)$ for any $n\in\bN$ \emph{without} knowing the value of $n$. Dually, realizers of existential statements witness the existence of a valid instantiation for the existentially quantified variable without actually computing its value.
However, we seek a computational interpretation of the Fan Theorem such that \emph{its realizer actually computes} the uniform bound for the bar.
To overcome this, we rely on a standard technique and use \emph{relativized quantifications}: instead of $\forall x,\varphi(x)$, we consider
formulas of the shape $\forall x,\sortPredS{\Nat}{x} \to \varphi(x)$, where the proposition $\sortPredS{\Nat}{x}$ states that $x$ is indeed a natural number. A realizer of this statement will now have to realize  $\sortPredS{\Nat}{n}\to \varphi(n)$, that is to realize $\varphi(n)$ provided a realizer of $\sortPredS{\Nat}{n}$, \emph{i.e.} a term computing the value of $n$. The realizability model is introduced in \Cref{s:realizability}, we begin with the definition of HOL formulas for our interpretation.

In order for our realizers to compute with trees, that is to say with paths (via functions in $\bN\to\bB$), prefixes of paths (\emph{i.e.} lists on booleans) and (decidable) sets of lists, we therefore consider sorts accounting for natural numbers, lists, booleans, propositions and functions, while formulas are usual HOL propositions extended with a relativization predicate for each sort.

\begin{definition}[Sorts]
  The set of sorts $\Sort$ is inductively defined by:
  \[S,T \Coloneq \Nat \mid \Bool \mid \List(S)\mid S \times T \mid S \to T \mid \Prop\]
\end{definition}

\begin{definition}[Formulas]
 Formulas are inductively defined by:
  $$\varphi,\psi \Coloneq S(\termt) \mid \varphi\to\psi \mid \varphi \land \psi \mid \forall x^S,\varphi \mid \exists x^S,\varphi \eqno(S\in\Sort)$$
where $\termt$ is a HOL-term (\textit{c.f.} \Cref{def:hol_terms})
\end{definition}

With this set of sorts, we give a syntax for well-typed terms. We use bold font for the syntactic HOL terms, to distinguish them from the $\lambda$-calculus terms we introduce later. The only exception is to denote an element in $\Prop$, for which we use $\varphi,\psi\ldots$

The HOL term constructors are akin to system T: there are constructors for abstraction and application for functions, constructors for pairing and projections, canonical constructors and recursor the different data types ($\Nat,\Bool,\List$). The main difference lies in the logical component, as we also add propositional constructors for the formulas above.
As usual, we fix a denumerable set $\Xt$ of variables which we denote by $\varx,\bvary,\ldots$ and we define \emph{(HOL-)contexts} as lists of pairs $(\varx : S)$ where $\varx \in \Xt$ and $S \in \Sort$. We denote the set of (HOL-)contexts by $\Hctx$ and will write its elements $\Gamma,\Delta,\ldots$

\begin{definition}[HOL-terms]
  \label{def:hol_terms}
  A well-typed (HOL-)term $\termt$ of sort $S$ in a context $\Gamma$, which we denote by $\Gamma\vdash \termt:S$, is defined by the inductive relation given in Figure 1.
  \end{definition}
  \begin{figure}[t]
  \begin{mathpar}
  \ruleUnary{$(\varx : S) \in \Gamma$}{$\Gamma\vdash \varx : S$}

  \ruleUnary{$\Gamma, \varx : S \vdash \termt : T$}{$\Gamma\vdash \termlam \varx.\termt : S \to T$}

  \ruleBinary{$\Gamma\vdash\termt : S \to T$}{$\Gamma\vdash\termu : S$}{$\Gamma\vdash \termt(\termu) : T$}

  \ruleBinary{$\Gamma \vdash \termt : S$}{$\Gamma\vdash \termu : T$}{$\Gamma \vdash \langle \termt, \termu \rangle : S \times T$}

  \ruleUnary{$\Gamma\vdash \termt : S \times T$}{$\Gamma\vdash \termpi_1(\termt) : S$}

  \ruleUnary{$\Gamma\vdash \termt : S \times T$}{$\Gamma\vdash \termpi_2(\termt) : T$}

  \ruleAx{$\Gamma\vdash \termZ : \Nat$}

  \ruleUnary{$\Gamma\vdash \termt : \Nat$}{$\Gamma\vdash \termS(\termt) : \Nat$}

  \ruleTernary{$\Gamma\vdash \termt : S$}{$\Gamma\vdash \termu : \Nat \to S \to S$}{$\Gamma\vdash \termv : \Nat$}{$\Gamma\vdash \termrec_{\Nat}(\termt,\termu,\termv) : S$}

  \ruleAx{$\Gamma\vdash \termtt : \Bool$}

  \ruleAx{$\Gamma\vdash \termff : \Bool$}

  \ruleTernary{$\Gamma\vdash \termt : S$}{$\Gamma\vdash \termu : S$}{$\Gamma\vdash \termv : \Bool$}{$\Gamma\vdash \termrec_{\Bool}(\termt,\termu,\termv) : S$}

  \ruleTernary{$\Gamma\vdash \termt : T$}{$\Gamma\vdash \termu : S \to \List(S) \to T \to T$}{$\Gamma\vdash \termv : \List(S)$}{$\Gamma\vdash \termrec_{\List(S)}(\termt,\termu,\termv) : T$}

  \ruleAx{$\Gamma\vdash \termnil : \List(S)$}

  \ruleBinary{$\Gamma\vdash \termt : S$}{$\Gamma\vdash \termu : \List(S)$}{$\Gamma\vdash \termt\termcons\termu : \List(S)$}

  \ruleBinary{$\Gamma\vdash \varphi : \Prop$}{$\Gamma\vdash \psi : \Prop$}{$\Gamma\vdash \varphi \to \psi : \Prop$}

  \ruleUnary{$\Gamma, \varx : S \vdash \varphi : \Prop$}{$\Gamma\vdash \forall \varx^S, \varphi : \Prop$}

  \ruleBinary{$\Gamma\vdash \varphi : \Prop$}{$\Gamma\vdash \psi : \Prop$}{$\Gamma\vdash \varphi \land \psi : \Prop$}

  \ruleUnary{$\Gamma, \varx : S \vdash \varphi : \Prop$}{$\Gamma\vdash \exists \varx^S, \varphi : \Prop$}

  \ruleUnary{$\Gamma\vdash \termt : S$}{$\Gamma \vdash \sortPred{\termt} : \Prop$}
  \end{mathpar}
   \label{fig:hol_terms}
   \caption{Well-typed HOL terms}   
  \end{figure}

A model of such a syntax must give a semantic interpretation of each sort. In particular, there must be an interpretation for the sort $\Prop$. From the constructors of this sort, the interpretation of $\Prop$ must have a function interpreting $\land$ and $\to$, and functions interpreting the quantifications $\forall$ and $\exists$. We postpone the introduction of the exact interpretation of $\Prop$, and parametrize the model by a Heyting prealgebra $H$ equipped with two functions $\bigcap,\bigcup : \powerset (H) \to H$ representing unions and intersections. Finally, to interpret $\Prop$, we need an interpretation of $\sortPred{\termt}$, for which we add an abstract encoding function $\cod -$ giving for each interpretation of a term an object of $H$.
The other sorts are given their natural set theoretic semantics.

\begin{definition}[Semantics]\label{def:sem}
  Let $(H,\leqH)$ be a Heyting pre-algebra with an intersection and a union operation $\bigcup,\bigcap : \powerset (H) \to H$.
  For each sort $S \in \Sort$, we associate a set $\sem S$ (which we will also write $\bS$):
  \begin{multicols}{2}
  \begin{itemize}
  \item $\sem{\Nat} \defeq \bN$
  \item $\sem{\Bool} \defeq \bB$
  \item $\sem{\List(S)} \defeq \sem S ^\star$
  \item $\sem{S \times T} \defeq \sem S \times_{\Set} \sem T$
  \item $\sem{S \to T} \defeq {\sem T}^{\sem S}$
  \item $\sem{\Prop} \defeq H$
  \end{itemize}
  \end{multicols}
  \noindent Suppose given a function associating to each object a set of codes (possibly empty):
  \[\begin{array}{ccccc}
  \cod - &:& \bigcup_{S \in \Sort} \sem{S} & \longrightarrow & H \\
  & & s &\longmapsto & \cod s
  \end{array}\]
  Let $\termrec_{\bN}$ (resp. $\termrec_{\bB}$, resp. $\termrec_{\bL}$) be the recursors given by the initial algebra structure of $\bN$ (resp. $\bB$, resp. $\sem S^\star$); $\smallfrown$ the operation which, given a word $u$ and a letter $a$, appends $a$ to $u$ to make the new word $ua$; $\implH$ the implication of $H$ and $\landH$ its meet.
  Given a well-typed term $\Gamma \vdash \termt : S$, we map it to its semantics
  $ \sem{\Gamma \vdash \termt : S} : \prod_{T \in \Gamma} \sem T \longrightarrow \sem S$
  by the usual set-theoretic interpretation:

  \begin{itemize}
  \item $\sem{\varx_1 : S_1,\cdots , \varx_n : S_n\vdash \varx_i : S_i} \defeq \pi_i^n$
  \item $\sem{\Gamma \vdash \termlam \varx.\termt : S \to T} \defeq (x \in \sem S) \mapsto (\overrightarrow{x} \in \sem \Gamma) \mapsto \sem{\Gamma, \varx : S\vdash \termt : T}(\overrightarrow{x},x)$

  \item $\sem{\Gamma\vdash \termt(\termu) : T} \defeq \eval\circ \langle\sem{\Gamma\vdash \termt : S \to T}, \sem{\Gamma\vdash \termu : S}\rangle$
  \item $\sem{\Gamma\vdash \langle \termt,\termu\rangle : S \times T} \defeq \langle \sem{\Gamma\vdash \termt : S}, \sem{\Gamma\vdash \termu : T}\rangle$
  \item $\sem{\Gamma\vdash \termpi_1(\termt) : S} \defeq \pi_1 \circ \sem{\Gamma\vdash \termt : S \times T}$
  \item $\sem{\Gamma\vdash \termpi_2(\termt) : T} \defeq \pi_2 \circ \sem{\Gamma\vdash \termt : S \times T}$
  \item $\sem{\Gamma\vdash \termZ : \Nat} \defeq (\overrightarrow{x} \in \sem\Gamma) \mapsto 0$
  \item $\sem{\Gamma\vdash S(\termt) : \Nat} \defeq (n \mapsto n + 1) \circ \sem{\Gamma\vdash \termt : \Nat}$
  \item$      \sem{\Gamma\vdash \termrec_{\Nat}(\termt,\termu,\termv) : S} \defeq\rec_{\bN}\circ\langle\sem{\Gamma\vdash \termt : S}, \sem{\Gamma\vdash \termu : \Nat \to S \to S}, \sem{\Gamma\vdash \termv : \Nat}\rangle$
        
  \item $\sem{\Gamma\vdash \termtt : \Bool} \defeq (\overrightarrow x \in \sem{\Gamma}) \mapsto \top$
  \item $\sem{\Gamma\vdash \termff : \Bool} \defeq (\overrightarrow x \in \sem{\Gamma}) \mapsto \bot$
  \item $\sem{\Gamma\vdash \termrec_{\Bool}(\termt,\termu,\termv) : S} \defeq \rec_{\bB}\circ\langle\sem{\Gamma\vdash \termt : S}, \sem{\Gamma\vdash \termu : S}, \sem{\Gamma\vdash \termv : \Bool}\rangle$
        
  \item $\sem{\Gamma\vdash \termnil : \List(S)} \defeq (\overrightarrow x \in \sem{\Gamma}) \mapsto \varepsilon$
  \item $\sem{\Gamma\vdash \termt \termcons \termu : \List(S)}\defeq \smallfrown \circ \langle\sem{\Gamma\vdash\termu : \List(S)},\sem{\Gamma\vdash \termt : S}\rangle$
  \item $\sem{\Gamma\vdash\termrec_{\List(S)}(\termt,\termu,\termv) : T} \defeq    \rec_{\bL}\circ\langle\sem{\Gamma\vdash \termt : T}, \sem{\Gamma\vdash \termu : S \to \List(S) \to T \to T}, \sem{\Gamma\vdash \termv : \List(S)}\rangle$
    
  \item $\sem{\Gamma\vdash \varphi \to \psi : \Prop} \defeq \implH\circ\langle\sem{\Gamma\vdash \varphi : \Prop},\sem{\Gamma\vdash \psi : \Prop}\rangle$
  \item $\sem{\Gamma\vdash \varphi \land \psi : \Prop} \defeq \landH\circ\langle\sem{\Gamma\vdash \varphi : \Prop}, \sem{\Gamma\vdash \psi : \Prop}\rangle$
  \item $\displaystyle\sem{\Gamma\vdash \forall \varx^S, \varphi : \Prop} \defeq (\overrightarrow x \in \sem{\Gamma}) \mapsto \bigcap_{s \in \sem S} \sem{\Gamma, \varx : S\vdash \varphi : \Prop}(\overrightarrow x, s)$
  \item $\displaystyle\sem{\Gamma\vdash \exists \varx^S, \varphi : \Prop} \defeq (\overrightarrow x \in \sem{\Gamma}) \mapsto \bigcup_{s \in \sem S} \sem{\Gamma, \varx : S\vdash \varphi : \Prop}(\overrightarrow x, s)$
  \item $\sem{\Gamma\vdash \sortPred{\termt} : \Prop} \defeq \cod - \circ \sem{\Gamma\vdash \termt : S}$
  \end{itemize}
\end{definition}

In all generality, the syntactic terms are given in a typing context, like $\Gamma\vdash \termt : S$. Thus, to construct an element of $\bS$, we need an environment $\rho$ which covers $\Gamma$.

\begin{notation}
  Given a HOL-context $\Gamma$ and a function $\displaystyle\termenv : \Xt \partialto \bigcup_{S \in \Sort} \bS$, we define
  \[\termenv\models \Gamma \defeq \forall (\varx : S) \in \Gamma, \termenv(\varx) \in \bS\]
  If $\Gamma \vdash \termt : S$ and $\termenv\models \Gamma$, then we write 
  $\sem{\termt}(\rho)$ for the canonical element in $\bS$ associated to this term.
\end{notation}

\section{The realizability model}
\label{s:realizability}

From a naive realizability model, the main issue to realize $\FT$ is
that a barred tree can be very ill-behaved.
For example, a tree can have arbitrary long finite paths,
as long as any infinite path is non computable.
The solution we adopt is to construct a realizability relation accounting
for possibly non-computable infinite paths:
using a semantics similar to Kripke semantics, the trees are forced to be
compatible with paths yet to be defined.
Then, we add infinite paths in the computational model by fixing
primitives $\oracle$ together with a reduction rule $\oracle\;\encode n \redi \encode{\alpha(n)}$,
where $\alpha$ is the infinite path we wish to add in the model.

Using this realizability notion, the algorithm realizing $\FT$ is an extensive
search among the finite binary words using the bar $b$ given as parameter.
For each natural number $n$, the algorithm tests whether $n$ is a uniform bound
for the predicate $B$.
Thus, two cases can appear:
\begin{itemize}
\item the algorithm can stop at some $n$.
In this case, $n$ is a uniform bound, so the algorithm indeed realizes a uniform bound by returning $n$
\item the algorithm can go on indefinitely.
This means that for any $n$, not every word of size $n$ satisfies the predicate,
hence that there is a word $w_n\in \bB^n \setminus B$ for any $n$.
In the meta-theory, we can then extract an infinite path $\alpha \notin B$
using $\WKL$: as $B$ is taken as the complementary of a tree, the words not in $B$ constitute a binary tree.
This is the point where the oracles come into play:
we can now use an oracle $\oracle$ to simulate $\alpha$,
and the Kripke semantics allows $b$ to take as argument the term $\oracle$.
Thus, we wish our Kripke-like semantics to be defined such that $b$ realizing a bar on $B$ not only means that $b$ computes as a bar for some given oracles, but also that it does so when new oracles are added. Finally, using a continuity argument, computing $b(\oracle)$ can be done only for a finite part of $\oracle$, which was already treated in the computation of the original algorithm, giving that both $B(\oracle)$ holds (because it extends the prefix given by a bar on $B$) and that $B(\oracle)$ does not hold (by our choice of $\alpha$). This rules out this case, which shows that the algorithm necessarily terminates.
\end{itemize}
To build a realizability model replicating this argument, we thus need to
implement oracles but also to structure the realizability relation
in a Kripke-like way: realizing $\varphi \to \psi$ not only means
that realizers of $\varphi$ are sent to realizers of $\psi$
for some given world (taken here to be context of functions working as oracles)
but also for future worlds (by considering extensions of this context).

\subsection{Lambda-calculus}

In Lubarsky and Rathjen's model\cite{LubRat13}, the argument mentioned above is implemented by taking a Kripke model of IZF. In this model, a realizability model is constructed based on Turing machines with oracle. The Kripke model itself uses as frame the set $\omega^{<\omega}$, and each world $\enviro$ corresponds to a finite set of oracles. Through a well-designed construction, Lubarsky and Rathjen manage to construct the model so that the realizability model taken at some world $\enviro$ are Turing machine computing with oracles in $\enviro$.

In comparison, our model relies on the $\lambda$-calculus, mainly to allow more explicit constructions (\textit{e.g.} real concrete terms can be given and proved to realize some given sentences).

\begin{definition}[Lambda-terms]
  We fix an enumerable set $\Xlam$ of $\lambda$-variables which will be written
  $x,y,\ldots$ and define inductively the set $\Lambda$ of lambda-terms by:
  \begin{align*}
    t,u  &\Coloneq  x \mid \lambda x.t \mid t\;u
     \mid \langle t,u\rangle \mid \pi_1\;t \mid \pi_2\;t
    \mid \lamZ \mid \lamS\;t \mid \rec_{\Nat}\;t\;u\;v
     \mid \rtt \mid \rff \mid \rec_{\Bool}\;t\;u\;v\\
    & \mid \nil \mid t\append u \mid \rec_{\List}\;t\;u\;v
     \mid \oracle_n
  \end{align*}
  where $n$ ranges over $\bN$. We assume the usual convention of $\alpha$-renaming of bound variables.
\end{definition}

Using our multiple worlds analogy, we parametrize the reduction on terms by a list of functions $\bN \to \bB$. In place of the frame $\omega^{<\omega}$ previously mentioned, our set of worlds is $(\bN \to \bB)^{<\omega}$, but every definition could be restricted to a subset of $\bN \to \bB$, for example by taking only functions of some given degree. The model of \cite{LubRat13}
can be obtained by taking the following restriction: fix a family $\{f_i\}_{i \in \bN}$ of functions $\bN \to \bB$ of strictly increasing Turing degrees, and only consider the contexts $\enviro$ where $\enviro_i$ agrees with $f_i$ on all but finitely many values.

\begin{definition}[Reduction context]
  Let $\funB$ be the set of set-functions $\bN \to \bB$. We denote by $\Oracle$ the set of lists of set-functions $\bN \to \bB$:
  $\Oracle \defeq \List(\funB)$.
  Elements of this set will be called reduction contexts. For any $\enviro \in \Oracle$, the $i$-th function of the list will be written $\enviro[i]$ and the length of $\enviro$ will be written $|\enviro|$.
\end{definition}

We assume the usual convention for substitution without capture of free variables.

\begin{notation}
  Given a partial map $\rho : \Xlam \partialto \Lambda$ and a term $t$, the simultaneous substitution of $t$ by $\rho$ is denoted $\rho(t)$. If $\rho$ is the function defined on the only point $x \in \Xlam$ by $x \mapsto u$, then we will write $t[u/x]$. If $\rho$ is $x_1 \mapsto t_1, x_2 \mapsto t_2, \cdots, x_n \mapsto t_n$ then we write $t[t_i/x_i]$.
\end{notation}

The reduction itself is the expected $\beta$-reduction, enriched by the reduction, for
any set-function $f : \bN \to \bB$ in the $i$-th place of the reduction context: $\oracle_i \;\encode{n} \mapsto \encode{f(n)}$
where $\encode{n}$ means $\lamS^n\;\lamZ$, the canonical encoding of integers in this $\lambda$-calculus, and the encoding of booleans is $\rtt$ and $\rff$, corresponding respectively to $\top \in \bB$ and $\bot \in \bB$.

\begin{definition}[Reduction]
  Let $\enviro \in \Oracle$.
  We define the relation $\mapsto_\enviro$ of immediate reduction by the following rules:
  \[\begin{array}{l@{~~}c@{~~}lr}
    (\lambda x.t)u & \rediE & t[u/x] \\
    \pi_i \langle t_1,t_2\rangle & \rediE & t_i & \forall i \in \{1,2\} \\
    \oracle_i\;\encode{n} & \rediE & \encode{\enviro[i](n)} & \forall i < |\enviro|\\
    \rec_{\Nat}\;t\;u\;\lamZ & \rediE & t \\
    \rec_{\Nat}\;t\;u\;(\lamS\;v) & \rediE & \multicolumn{2}{l}{u\;v\;(\rec_{\Nat}\;t\;u\;v) }\\
  \end{array}
  \vline
  \begin{array}{l@{~~}c@{~~}l}
    \rec_{\Bool}\;t\;u\;\rtt & \rediE & t \\
    \rec_{\Bool}\;t\;u\;\rff & \rediE &u \\
    \rec_{\List}\;t\;u\;\nil & \rediE &t \\
    \rec_{\List}\;t\;u\;(v \append w) & \rediE &u\;v\;w\;(\rec_{\List}\;t\;u\;w) \\
  \end{array}\]

  The reduction relation $\redE$ is the smallest relation containing $\rediE$ and which is compatible, meaning that it is closed by subterms. We write $\redERT$ for the reflexive and transitive closure of the relation $\redE$.
\end{definition}

As the reduction depends on the reduction context, we verify that extending the reduction context also extends the reduction.

\begin{notation}
  For $\enviro,\enviroT \in \Oracle$, we write $\enviro \infOr \enviroT$ when $\enviro$ is a prefix of $\enviroT$.

\end{notation}

\begin{proposition}
  If $\enviro, \enviroT \in \Oracle$ are such that $\enviro \infOr \enviroT$, then $\redE \subseteq \red_{\enviroT}$.
\end{proposition}

\begin{proof}
  It suffices to show that $\rediE\subseteq \redi_{\enviroT}$, which is straightforward by comparing the list of redexes of both reductions.
\end{proof}

\subsection{Saturated sets}

Propositions in realizability models are interpreted via the set of their realizers. Following the Brouwer-Heyting-Kolmogorov interpretation, realizers of a formula are expected to \emph{compute} accordingly to the formula they realize. In particular, the interpretation of propositions is usually made in terms of \emph{saturated} set of terms, \emph{i.e.} closed under anti-reduction.
In this setting, we therefore parametrize the notion of saturation by a reduction context.

The notion of truth value in our model is thus, in a world $\enviro$, the set of saturated sets for the relation $\rediE$. This truth value is local, in the sense that it only speaks about $\enviro$, so the adapted notion of truth value (for the Kripke interpretation) is given by family of saturated sets, for each $\enviro$.

\begin{definition}[Saturated set]
  Let $\enviro\in\Oracle$ and $A \subseteq \Lambda$.
  We call $A$ a $\enviro$-saturated set if it is closed by anti-reduction for $\redE$, and write $\SATE$ the set of $\enviro$-saturated sets:
  \[A \in \SATE \defeq \forall t,u \in \Lambda, t \redE u \implies u \in A \implies t \in A\]
  We define the set of global saturated subsets as follows:
  \[\SAT \defeq \left\{\left.(A_{\enviro}) \in \prod_{\enviro\in\Oracle} \SATE \right\vert
  \forall \enviro,\enviroT\in\Oracle, \enviro \infOr \enviroT \implies A_{\enviro} \subseteq A_{\enviroT}\right\}\]
\end{definition}

As with ordinary saturated sets, the different notions of saturated sets define complete lattices.

\begin{proposition}
  For any $\enviro \in \Oracle$, $\SATE$ is a complete sub-lattice of $\powerset(\Lambda)$. $\SAT$ is also a complete lattice for the pointwise inclusion and with the pointwise union and intersection.
\end{proposition}

The fact that $\SAT$ is taken to be the set of truth values means that we will use it to interpret $\Prop$ in the semantic interpretation of our HOL syntax. We thus show that this set can be equipped with a Heyting pre-algebra structure.

\begin{proposition}
\label{prop:SAT}
  Let $\varA,\varB \in \SAT$. Let then
  \begin{align*}
    \varA \infSAT \varB &\defeq \exists t \in \Lambda, \forall \enviro \in \Oracle, \forall u \in \termAE, tu \in \termBE\\
    \varA \impliesSAT \varB &\defeq \enviro \mapsto \{ t \in \Lambda \mid \forall \enviroT \supOr \enviro, \forall u \in \termA{\enviroT}, tu \in \termB{\enviroT}\}\\
    \varA\landSAT\varB &\defeq \enviro \mapsto \{ t \in \Lambda \mid (\pi_1\;t\in \termAE) \land (\pi_2\;t \in \termBE)\}
  \end{align*}
  This defines a Heyting pre-algebra.
\end{proposition}
\begin{proof}

The fact that the operations are well defined is standard and uses the compatibility of the relation.

  We show that $\infSAT$ and $\landSAT$ are adjoints, meaning the following:
  \[\varA \infSAT \varB \impliesSAT \varC \iff \varA\landSAT \varB\infSAT \varC\]
  \begin{itemize}
  \item Suppose there is $t$ such that for any $\enviro,\enviroT\in\Oracle$, $u \in \termAE, v \in \termB{\enviroT}$ and such that $\enviro \infOr \enviroT$, then $t\;u\;v \in \termC{\enviroT}$. Then, for $\enviro \in \Oracle$ and $u \in \termAE\landSAT\termBE$, it holds that $\pi_1\;u\in\termAE$ and $\pi_2\;u\in\termBE$, so $t\;(\pi_1\;u)\;(\pi_2\;u)\in\termCE$. By antireduction, $\lambda x.t\;(\pi_1\;x)\;(\pi_2\;x)$ thus witnesses that $\varA \landSAT \varB \infSAT \varC$.
  \item Suppose there exists $t$ such that for any $\enviro\in\Oracle$ and $u \in \termAE \landSAT \termBE$, $tu \in \termCE$. Then,\linebreak let \mbox{$\enviro,\enviroT\in\Oracle$} be such that $\enviro\infOr \enviroT$ and $u \in \termAE$. By inclusion, $u \in \termA{\enviroT}$, so for any $v \in \termB{\enviroT}$, we have $t\;\langle u,v\rangle \in \termC{\enviroT}$. By antireduction, we therefore conclude that $\lambda x\;y.t\;\langle x,y\rangle$ is a witness that \mbox{$\varA\infSAT \varB \impliesSAT \varC$}.
  \end{itemize}
  Hence $\SATE$ and $\SAT$ are Heyting pre-algebras.
\end{proof}

\begin{remark}\label{rmk:inclusion}
  The preorder $\infSATE$ contains $\subseteq$ with the witness $t = \lambda x.x$. For this reason, the operator $\bigcap$ defines a lower bound, even though not the greatest.
\end{remark}

\subsection{Realizability relation}

The realizability relation relates the $\lambda$-calculus and the HOL model. The first step to relate the two is to instantiate the semantic defined previously with a Heyting prealgebra interpreting $\Prop$. As is expected, this instantiation is done by taking $\sem{\Prop}$ to be the set of saturated sets. Be it $\SATE$ or $\SAT$, those sets are equipped with a Heyting prealgebra structure and both intersection and union operations.

The only thing left to be defined is the $\cod -$ operation.

\begin{definition}[Code of an element]
  We define by induction, for any $S \in \Sort$ and any element $s \in \bS$, the set $\cod s \in \SAT$:
  \begin{itemize}
  \item if $S = \Nat$, then for $n \in \bN$,
    $\cod{n} \defeq \enviro \mapsto \{ t \in \Lambda \mid t \redERT \overline n\}$;
  \item if $S = \Bool$, then
    $\cod{\top} \defeq \enviro \mapsto \{ t \in \Lambda \mid t \redERT \rtt\}\quad\text{ and }\quad\cod{\bot} \defeq \enviro\mapsto \{ t \in \Lambda \mid t \redERT \rff\}$;
  \item if $S = \List(T)$, then
    $\cod{\varepsilon} \defeq \enviro \mapsto\{ t \in \Lambda \mid t \redERT \nil \}$
    and for all $x \in \bT^\star$, $y \in \bT$,
    \mbox{$\cod{x \smallfrown y} \defeq \enviro\mapsto \{ t \in \Lambda \mid \exists u \in \codE x, \exists v \in \codE y, t \redERT v \append u\}$};
  \item if $S = T \times U$, then for all $x \in \bT$, $y \in \bU$,
    $\cod{(x,y)} \defeq \cod{x} \landSAT \cod{y}$;
    
  \item if $S = T \to U$, then for all $f : \bT \to \bU$,
    $\cod f \defeq \bigcap_{x \in \bT} \cod x \impliesSAT \cod{f(x)}$;
    
  \item if $S = \Prop$, then for all $\varA \in \SAT$,
    $\cod{\varA} \defeq \varA$.
  \end{itemize}
  For each $\enviro\in\Oracle$, we define $\codE s$ by $\codE s \defeq (\cod s)_\enviro$.
\end{definition}

The fact that $\codE s \in\SATE$ is a straightforward induction on the set of sorts. We postpone the proof that $\enviro\infOr \enviroT \implies \codE s \subseteq \codP s {\enviroT}$ to the  \Cref{prop.monotonicity}, as it is a particular case of a proposition of the realizability interpretation.

We now have a semantic interpretation of our initial HOL syntax, where propositions are sets of terms. The realizability relation then defines, for a syntactic proposition $\vdash \varphi : \Prop$, an object $\sem{\varphi} \in \sem{\Prop}$. In a way, the relation is simply $t \in \cod{\sem{\varphi}(\termenv)}$ for $\Gamma\vdash \varphi : \Prop$ and $\rho\models \Gamma$, but we prefer to give an explicit definition of this relation.

\begin{definition}[Realizability relation]\label{def:real}

Let $\enviro \in \Oracle$, $\Gamma \in \Hctx$, $\termenv \models \Gamma$ and $\Gamma\vdash \varphi : \Prop$. We define by induction the realizability relation:
\[\begin{array}{lcl}
   t \realPP \sortPred{\termt} &\defeq& t \in \codE{\sem{\termt}(\termenv)}
      \\
      t \realPP \varphi \to \psi &\defeq& \forall \enviroT \supOr\enviro, u \realP{\enviroT}{\termenv} \varphi \implies tu \realP{\enviroT}{\termenv}\psi
      \\
      t \realPP \varphi \land \psi &\defeq& (\pi_1\;t \realPP \varphi) \land (\pi_2\;t \realPP \psi)
     \end{array}
     ~~
     \vrule~~
     \begin{array}{lcl}
      t \realPP \forall \varx^S, \varphi &\defeq& \forall s \in \bS, t\realP{\enviro}{\termenv[\varx \mapsto s]} \varphi
      \\
      t \realPP \exists \varx^S, \varphi& \defeq& \exists s \in \bS, t \realP{\enviro}{\termenv[\varx \mapsto s]} \varphi
     \end{array}
  \]
If $\termenv = \varnothing$ (in which case $\Gamma = \nil$), then we only write $t \realP{\enviro}{} \varphi$.
Finally, we define the universal realizability relation by
  $t \realUP{\termenv} \varphi \defeq \forall \enviro \in \Oracle, t \realP{\enviro}{\termenv}\varphi$.
\end{definition}

The following proposition justifies that the definitions give saturated sets, in the sense that they are monotone with regard to the order on reduction contexts.

\begin{proposition}\label{prop.monotonicity}
  Let $\enviro, \enviroT \in \Oracle$, $\enviro \infOr \enviroT$, $\Gamma \in \Hctx, \termenv \models \Gamma, \Gamma \vdash \varphi : \Prop$. Then, for every $t$, we have the following implication: $t \realPP \varphi \implies t \realP{\enviroT}{\termenv} \varphi$.
\end{proposition}
\begin{proof}
We prove this by induction on $\varphi$ (and thus, for the case where $\varphi = \sortPred{\termt}$, by induction on $S$):
  \begin{itemize}
  \item if $S = \Nat$, then $t \realPP \sortPredS{\Nat}{\termt}$ means that $t \redERT \overline n$, thus $t \redRTP{\enviroT} \overline n$, so $t \realP{\enviroT}{\termenv} \sortPredS{\Nat}{\termt}$.
  \item if $S \in \{\Bool, \List(T), T \times U, \Prop\}$, the argument is the same.
  \item if $S = T \to U$, then this is just a consequence of the case of implication and universal quantification.
  \item if $\varphi = \psi \to \chi$, then let $\enviroTT \supOr\enviroT$ and $u \realP{\enviroTT}{\termenv} \psi$. By transitivity, $\enviro \infOr \enviroTT$, so by hypothesis on $t$, $tu \realP{\enviroTT}{\termenv} \psi$.
  \item if $\varphi = \psi \land \chi$, then we can conclude directly by induction hypothesis.
  \item the cases $\forall, \exists$ are the same: the induction hypothesis goes through without issue.
  \end{itemize}
  Hence the monotonicity of realizability with regard to the order on reduction contexts.
\end{proof}
\begin{notation}
  For a formula $\varphi$, we write
  \twoelt{  \realFP{\varphi}{\termenv}{} \defeq \{ t \in \Lambda \mid t \realUP{\termenv} \varphi \}}
   {\realF{\varphi} \defeq \{ t \in \Lambda \mid t \realU \varphi\}}
\end{notation}

\begin{notation}
  We define the relativized universal quantification of a proposition $\varphi$ \linebreak
  as
  $\displaystyle\forall \varx^{\{S\}}, \varphi \defeq \forall \varx^S, S(\varx) \to \varphi$.
  Thus, when realizing a formula like $\forall \varx^{\{S\}}, \varphi$, it suffices to suppose that there is an object $s \in \bS$ with a code $t$ and to realize $\varphi$ using the data $t$.

  The relativized existential quantification is defined by $\exists \varx^{\{S\}}, \varphi \defeq \exists \varx^{S}, S(\varx) \land \varphi$.
  This type is naturally equipped with both
  $\pi_1 \realU \varphi \land \psi \to \varphi$ and $\pi_2 \realU \varphi \land \psi \to \psi$.
  This means that, if $t\realP{\enviro}{\termenv} \exists\varx^{\{S\}}, \varphi(\varx)$, then there exists some $s \in \bS$ such that $\pi_1\;t$ is a code of $s$ (for the reduction context $\enviro$) and $\pi_2\;t \realP{\enviro}{\termenv[\bvary\mapsto s]} \varphi(\bvary)$ with $\bvary$ a fresh variable.
\end{notation}

\subsection{Adequacy}

The main result to ensure the soundness of a realizability model is called the adequacy lemma. This lemma has several implications and is based on the idea that typed terms are realizers. If typing is seen as a syntactic and decidable specification on programs, then the adequacy means that programs satisfying the syntactic specification associated to a proposition $\varphi$ also satisfy the semantic specification associated to $\varphi$.

From a logical point of view, the Curry-Howard correspondence also tells us that these typing rules translate to inference rules. Indeed, formal proofs of a proposition $\varphi$, based on natural deduction, can be associated to $\lambda$-terms $t$ such that $\vdash t : \varphi$. Using this correspondence, the adequacy lemma also means that, for any two statements $\varphi,\psi$ such that $\varphi$ is realized and $\psi$ is logically entailed by $\varphi$, $\psi$ is also realized. This makes the set $\ThReal{\enviro}$ of realized propositions at some context $\enviro$, and the set $\ThRealU$ of uniformly realized propositions, into a logical theory, closed by deduction. This also means that the theory is consistent, as there are predicates with no realizers (hence non realized formulas, in particular $\bot$). The adequacy lemma is essential to show that our model separates $\FT$ from $\WKL$, as this shows that there is a consistent theory (namely $\ThRealU$) containing $\FT$ and not containing $\WKL$.

The proof of the adequacy lemma proceed by induction on the typing relation. For the cases involving universal (resp. existential) quantification, an additional lemma is required to relate the realizability of $\varphi[\termt/\varx]$ and the realizability of $\varphi$ where $\rho$ is enriched by $\varx\mapsto \rho(\termt)$.

\begin{lemma}
  Let $\enviro \in \Oracle$, $\Gamma \in \Hctx$, $\termenv \models \Gamma$ and suppose that $\Gamma, \varx : S \vdash \varphi : \Prop$ and $\Gamma\vdash \termt : S$. The following equivalence holds:
  $t \realPP \varphi[\termt/\varx] \iff t \realP{\enviro}{\termenv[\varx\mapsto \termenv(\termt)]}\varphi$.
\end{lemma}

\begin{proof}
 We must first prove by induction on terms $\termu$ that $\termenv(\termu[\termt/\varx]) = \termenv[\varx \mapsto \termenv(\termt)](\termu)$. Then, by induction on $\varphi$:
 \begin{itemize}
 \item if $\varphi = \sortPred{\termu}$, the equality on terms entails  $t \in \codE{\termenv(\termu[\termt/\varx])} \iff t \in \codE{\termenv[\varx\mapsto \termenv(\termt)](\termu)}$.
 \item the other four cases are straightforward by using the induction hypothesis to replace $\realPP \varphi[\termt/\varx]$ by $\realP{\enviro}{\termenv[\varx\mapsto\termenv(\termt)]} \varphi$.\qedhere
 \end{itemize}

\end{proof}

We also introduce the typing system we consider for this model. It can be seen as rules for logical deductions in HOL and rules describing the behavior of $\Nat,\Bool,\List$, \textit{i.e.} constructor rules saying that standard elements are indeed in the expected sort, and induction principles.

\begin{definition}[Typing system]
  We define a ($\lambda$-)context as a list $\Xi \in \List(\Xlam \times \Prop)$, whose elements we will write $(x : \varphi)$.

  The typing relation $\Gamma\mid \Xi \vdash t : \varphi$ is defined by induction by the rules in~\Cref{fig:typing_rules}.

\end{definition}
\begin{figure*}[t]

  \begin{mathpar}
    \ruleUnaryL{$(x : \varphi) \in \Xi$}{$\Gamma\mid \Xi \vdash x : \varphi$}{Ax}

    \ruleUnaryL{$\Gamma\mid \Xi, x : \varphi \vdash t : \psi$}{$\Gamma\mid \Xi \vdash \lambda x.t : \varphi \to \psi$}{$\to_\mathrm i$}

    \ruleBinaryL{$\Gamma\mid \Xi \vdash t : \varphi \to \psi$}{$\Gamma\mid \Xi \vdash u : \varphi$}{$\Gamma\mid\Xi\vdash t\;u : \psi$}{$\to_\mathrm e$}

    \ruleBinaryL{$\Gamma\mid \Xi \vdash t : \varphi$}{$\Gamma\mid \Xi \vdash u : \psi$}{$\Gamma\mid\Xi \vdash \langle t,u \rangle : \varphi \land \psi$}{$\land_\mathrm i$}

    \ruleUnaryL{$\Gamma\mid \Xi \vdash t : \varphi \land \psi$}{$\Gamma\mid\Xi \vdash \pi_1\;t : \varphi$}{$\land_\mathrm e^1$}

    \ruleUnaryL{$\Gamma\mid \Xi \vdash t : \varphi \land \psi$}{$\Gamma\mid \Xi \vdash \pi_2\;t : \psi$}{$\land_\mathrm e^2$}

     \ruleUnaryL{$\Gamma, \varx : S \mid \Xi \vdash t : \varphi$}{$\Gamma\mid \Xi \vdash t : \forall \varx^S, \varphi$}{$\forall_\mathrm i$}

    \ruleBinaryL{$\Gamma\mid \Xi \vdash t : \forall \varx^S, \varphi$}{$\Gamma\vdash \termt : S$}{$\Gamma\mid \Xi \vdash t : \varphi[\termt / \varx]$}{$\forall_\mathrm e$}

    \ruleBinaryL{$\Gamma\mid \Xi \vdash t : \varphi[\termt/\varx]$}{$\Gamma\vdash \termt : S$}{$\Gamma\mid \Xi \vdash t : \exists \varx^S, \varphi$}{$\exists_\mathrm i$}

    \ruleBinaryL{$\Gamma\mid \Xi \vdash t : \exists \varx^S, \varphi$}{$\Gamma, \varx : S \mid \Xi \vdash u : \varphi \to \psi$}{$\Gamma\mid \Xi \vdash u\;t : \psi$}{$\exists_\mathrm e$}

    \ruleAxL{$\Gamma\mid \Xi \vdash 0 : \sortPredS{\Nat}{\termZ}$}{$\Nat_\mathrm i^0$}

    \ruleUnaryL{$\Gamma\mid\Xi\vdash t : \sortPredS{\Nat}{\termt}$}{$\Gamma\mid\Xi\vdash S\;t : \sortPredS{\Nat}{S(\termt})$}{$\Nat_\mathrm i^S$}

    \ruleAxL{$\Gamma\mid \Xi\vdash \rec_{\Nat} : \forall X^{\Nat \to \Prop},\sortPredS{X}{\termZ} \to (\forall \varn^{\{\Nat\}}, \sortPredS{X}{\varn} \to \sortPredS{X}{\termS(\varn})) \to \forall \varn^{\{\Nat\}}, \sortPredS{X}{\varn}$}{$\Nat_\mathrm e$}

    \ruleAxL{$\Gamma\mid\Xi\vdash \rtt : \sortPredS{\Bool}{\termtt}$}{$\Bool_\mathrm i^\top$}

    \ruleAxL{$\Gamma\mid\Xi\vdash \rff : \sortPredS{\Bool}{\termff}$}{$\Bool_\mathrm i^\bot$}

    \ruleAxL{$\Gamma\mid\Xi\vdash \rec_{\Bool} : \forall X^{\Bool \to \Prop}, \sortPredS{X}{\termtt} \to \sortPredS{X}{\termff} \to \forall \varx^{\{\Bool\}}, \sortPredS{X}{\varx}$}{$\Bool_\mathrm e$}

    \ruleAxL{$\Gamma\mid\Xi\vdash \nil : \sortPredS{\List(S)}{\termnil}$}{$\List_\mathrm i^{\nil}$}

    \ruleBinaryL{$\Gamma\mid\Xi\vdash t : \sortPred{\termt}$}{$\Gamma\mid \Xi\vdash u : \sortPredS{\List(S)}{\termu}$}{$\Gamma\mid\Xi\vdash t\append u : \sortPredS{\List(S)}{\termt \termcons \termu}$}{$\List_\mathrm i^{\append}$}

   \scalebox{0.88}{\ruleAxL{$\!\Gamma\mid\Xi \vdash \rec_{\List}\! :\! \forall X^{\List(S) \to \Prop}\!, \sortPredS{X}{\termnil} \to (\forall \varx^{\{S\}}\!, \forall \vary^{\{\List(S)\}}\!, \sortPredS{X}{\vary} \to \sortPredS{X}{\varx \termcons \vary}) \to \forall \varx^{\{\List(S)\}}\!\!, \sortPredS{X}{\varx}$}{$\List_\mathrm e$}}

  \end{mathpar}

 \caption{Typing rules}
 \label{fig:typing_rules}
\end{figure*}

\begin{theorem}[Adequacy]\label{thm:adequacy}
  Let $\enviro \in \Oracle$, $\Gamma \in \Hctx$, $\termenv \models \Gamma$, $\varphi_i,\varphi$ be formulas and $t_i,t$ be terms such that
  \[\begin{cases}
  \Gamma\vdash \varphi_i : \Prop \qquad \forall i = 1,\ldots,n\\
  \Gamma\vdash \varphi : \Prop
  \end{cases}
  \quad \text{and} \quad
  \begin{cases}
  t_i \realPP \varphi_i \qquad \forall i = 1,\ldots,n\\
  \Gamma \mid x_1 : \varphi_1,\ldots,x_n : \varphi_n \vdash t : \varphi
  \end{cases}\]
  then $t[t_i/x_i] \realPP \varphi$.
\end{theorem}
\begin{proof}

 The proof is by induction on the typing derivation:
 \newcommand{\case}[2]{\emph{Case \emph{(#1)} with #2.}}
 \newcommand{\Case}[1]{\emph{Case \emph{(#1)}.}}
 \newcommand{\Cases}[1]{\emph{Cases \emph{(#1)}.}}
  \begin{itemize}
  \item \case{Ax}{$t = x_i$} The result follows from the hypotheses.
  \item \case{$\to_\mathrm i$}{$\lambda x.t : \psi \to \chi$}
  Let $\enviroT \supOr\enviro$ and $u \realP{\enviroT}{\termenv} \psi$, let us prove that $(\lambda x.t)u \realP{\enviroT}{\termenv} \chi$. By hypothesis, $t[t_i/x_i][u/x] \realP{\enviroT}{\termenv} \chi$, but then it suffices to use the fact that $\realFP{\chi}{\termenv}{\enviroT}$ is closed by antireduction.
  \item \Case{$\to_\mathrm e$} This case is straightforward by definition of realizing $\psi \to \chi$.
  \item \case{$\land_\mathrm i$}{$\langle t,u \rangle : \psi \land \chi$}
  We know by induction hypothesis that $t[t_i/x_i] \realPP \psi$ and that $u[t_i/x_i] \realPP \chi$. Moreover, $\pi_1\; \langle t,u \rangle \redE t$ and $\pi_2\;\langle t,u \rangle \redE u$, so $\pi_1\;(\langle t,u\rangle[t_i/x_i]) \realPP\psi$ and $\pi_2\;(\langle t,u\rangle[t_i/x_i]) \realPP \chi$ by saturation, hence $\langle t,u\rangle [t_i/x_i] \realPP \psi\land \chi$.
  \item \Cases{$\land_\mathrm e$}
  Both cases are straightforward by definition of realizing a conjunction.
  \item \case{$\forall_\mathrm i$}{$t : \forall \varx^S, \psi$}
  Using the induction hypothesis, for any $\termenv' \models \Gamma, \varx : S$,  we get that $t[t_i/x_i] \realP{\enviro}{\termenv'} \psi$. For any $s \in \bS$, $\termenv[\varx \mapsto s] \models \Gamma$, so $t[t_i/x_i] \realP{\enviro}{\termenv[\varx\mapsto s]} \psi$ which is, by definition, $t[t_i/x_i] \realPP \forall \varx^S,\psi$.
  \item \case{$\forall_\mathrm e$}{$t : \psi[\termt/\varx]$}
  By definition of realizing $\forall \varx^S, \psi$ and using the substitution lemma.
  \item \case{$\exists_\mathrm i$}{$t : \exists \varx^S, \varphi$}
  By induction hypothesis, we know that $\sem{\termt}(\termenv) \in \bS$ and that $t \realP{\enviro}{\termenv[\varx \mapsto \sem{\termt}(\termenv)]} \varphi$, so we indeed have some $s \in \bS$ (namely $\sem{\termt}(\termenv)$) such that $t \realP{\enviro}{\termenv[\varx\mapsto s]}\varphi$, which is the expected result.
  \item \case{$\exists_\mathrm e$}{$u\;t : \psi$} By induction hypothesis, we know that for any $\termenv\models \Gamma, \varx : S$, we have $u \realPP \varphi \to \psi$. In particular, by induction hypothesis there exists $s \in \bS$ such that $t \realP{\enviro}{\termenv[\varx \mapsto s]} \varphi$, but then $\termenv[\varx\mapsto s]\models \Gamma, \varx : S$ so we can apply $t$ to $u$ to find that $u\;t\realPP \psi$.
  \item The cases for $\Nat$ or $\Bool$ are analogous to the cases for $\List$.
  \item \Case{$\List_\mathrm i^{\nil}$} Indeed, $\nil \redERT \nil$.
  \item \Case{$\List_\mathrm i^{\append}$} By induction hypothesis.
  \item \Case{$\List_\mathrm e$} Let $X$ be a predicate on $\List(S)$, $\enviroT \supOr\enviro$ and
    \[
    u \realP{\enviroT}{\termenv} X(\termnil)\qquad
    v \realP{\enviroT}{\termenv} \forall \varx^{\{X\}}, \forall \bvary^{\{\List(S)\}}, X(\bvary) \to X(\varx \termcons \bvary)\qquad
    w \realP{\enviroT}{\termenv} \List(S)(\varx)
    \]
    we want to prove that $t = \rec_{\List}\;u\;v\;w$ realizes $X(\varx)$.

    The object $\sem{\varx}(\termenv)$ is a list. By induction, it is either $\nil$ or $s \smallfrown s'$ for two elements $s \in \bS^\star, s' \in \bS$:
    \begin{itemize}
    \item if $\sem{\varx}(\termenv) = \nil$, then $w \redRTP{\enviroT} \nil$, $\rec_{\List}\;u\;v\;w \redRTP{\enviroT} u$ and $u \realP{\enviroT}{\termenv} X(\termnil)$. In particular, we get that $\rec_{\List}\;u\;v\;w\realP{\enviroT}{\termenv} X(\termnil)$.
    \item if $\sem{\varx}(\termenv) = s \smallfrown s'$, then $w \redRTP{\enviroT} w_1\append w_2$ for $w_1 \in \codP{s'}{\enviroT}$ and $w_2\in\codP{s}{\enviroT}$. In this case, by induction hypothesis, $\rec_{\List}\;u\;v\;w_2 \realP{\enviroT}{\termenv[\bvary \mapsto s']} \List(S)(\bvary)$, and
      \[\rec_{\List}\;u\;v\;w \redRTP{\enviroT} \rec_{\List}\;u\;v\;(w_1\append w_2) \redRTP{\enviroT} v\;w_2\;(\rec_{\List}\;u\;v\;w_2)\qedhere\]
      
    \end{itemize}
  \end{itemize}
 \end{proof}

As the adequacy is defined for any $\enviro\in\Oracle$, it is straightforward that $\realU$ is also adequate.

\begin{corollary}
For any $\enviro\in\Oracle$, the sets

\[\ThReal{\enviro} \defeq \{ \varphi \in \Prop \mid \exists t \in \Lambda, t \realP{\enviro}{} \varphi\}
 \quad\text{and}\quad \ThRealU \defeq \{ \varphi \in \Prop \mid \exists t \in \Lambda, t \realU \varphi\}\]

are closed by logical consequence. Moreover, as $\SAT$ contains $\varnothing$,
the false proposition $\bot \defeq \forall \varphi^{\Prop}, \varphi$
is not realized, so $\ThRealU$ (resp. $\ThReal{\enviro}$) is consistent.
\end{corollary}

\begin{notation}
  A lot of functions of our model are not described by any HOL-term but can have a realizer. Thus, we introduce the following notation for $t \in \Lambda, S \in \Sort, s \in \bS$:
  \[t \realU S(s) ~~\defeq ~~t \realUP{[\varx \mapsto s]} S(\varx)\]
  Given a $\lambda$-term $t$, there can be several objects $s,s' \in S$ such that $t$ is a code of $s$ (resp. $s'$). However, the intended behavior of $s$ (resp. $s'$) is given by the term $t$, and the choice of the object will not be relevant. For this reason, we will write
  \[t \realU S ~~\defeq~~ \exists s \in \bS, t \realU S(s)\]
  These notations can also be used with a reduction context, writing for instance $t\realP{\enviro}{} S$ to denote that $\exists s \in \bS, t \realP{\enviro}{} S(s)$.
\end{notation}

\section{A Realizer for the Fan Theorem}
\label{s:FT}
With our model constructed, and the proof that it describes
a consistent theory done, we are now ready to prove
that this model satisfies $\FT$. We also show
that $\WKL$ fails with a standard argument using a Kleene tree.
We start by defining precisely these principles, before going through a comprehensive
construction of the program that we use to realize \FT.
\subsection{Fan Theorem \& Weak \Konig's Lemma}

Now that we know both the logic we use and the model we consider,
let us give a formal definition of $\FT$.
We assume given the function $\alpha \mapsto \restr \alpha \varn$, where $\restr \alpha \varn$ is the
prefix of the $n$ first values of $\alpha$, given in a list,
and write $\ListInf$ for the prefix order on lists.

As we mentioned before, $\FT$ applies to the complement of a tree.
The way trees are formalized can vary, but in reverse mathematics and computability
it is standard to consider a tree as a predicate $T \subseteq \List(\bN)$
(where $\List$ is used in place of the set of finite words) closed by prefix,
meaning that $\ell \ListInf \ell' \implies \ell' \in T \implies \ell \in T$.
This means that the complement of a tree must satisfy the converse,
which we call a \emph{monotone} predicate:
\[\Mono^S(B)~~ \defeq~~ \forall \ell^{\List(S)}\,{\ell'}^{\List(S)}, \ell \ListInf \ell' \implies B(\ell) \implies B(\ell')\]
Naturally, when writing $\forall B^{\Mono^S}, \varphi$, we use the same relativization procedure as before.

The statement we use as $\FT$ (resp $\WKL$) are
\begin{align*}
\FT&\defeq \forall B^{\Mono^\Bool}\!\!\!, (\forall \alpha^{\{\Nat \to \Bool\}}, \exists \varn^{\{\Nat\}}, B(\restr\alpha \varn)) \Rightarrow
\exists \varn^{\{\Nat\}}, \forall \alpha^{\{\Nat\to\Bool\}}\!\!\!, B(\restr \alpha \varn)\\
\WKL&\defeq\forall T^{\Tree^\Bool}\!\!\!, (\forall \varn^{\{\Nat\}}, \exists \ell^{\{\List(\Bool)\}}, |\ell| = \varn \land T(\ell)) \Rightarrow
        \exists \alpha^{\{\Nat \to \Bool\}}\!\!\!, \forall \varn^{\{\Nat\}}\!\!\!, T(\restr \alpha \varn)
\end{align*}

$\FT$ is thus a rewriting of the contrapositive of $\WKL$, replacing a tree by its complement, a monotone predicate. However, the statement of $\FT$ varies in the literature. In \cite{LubRat13} on which we base our model, $\FT$ is given on binary trees the same way we do here. In \cite{BreHer21}, however, $\FT$ is stated with a finite set instead of $\Bool$: in fact, our construction perfectly works in this setting because there is no more computational difficulty in the finite case, as long as the bound on the finite set is known \textit{a priori}. Another statement, which would make $\FT$ dual to $\KL$, would be to consider $T : \List(\bN) \to \Prop$ (the complement of $B$, a tree) with a finite branching condition saying that $T \cap \bN^n$ is always a finite set, in which case our models would not satisfy the principle.

\subsection{First exploration of the model}

Given our model, any closed term typable in system T can be written as a closed term and be realized by a term canonically associated to it. This means that, for example, the functions $+$ or $\times$ can be expressed both as objects of the sort $\Nat \to \Nat \to \Nat$ and as realizers computing these functions.

For example, every boolean operation $\land,\lor,\lnot$ can be written using $\rec_{\Bool}$. Similarly, functions on lists that can be defined by a fold function can be written inside our system both in HOL and as realizer. We thus assume given functions like the length $|\ell|$ of a list $\ell$.

In particular, for this reason, any sort on the grammar
\[S,T\Coloneq \Bool\mid\Nat\mid\List(S)\mid S\times T\]
has decidable equality: they even have decidable order $\leq$ where
\begin{itemize}
\item if $b,b' : \Bool$, $b \leq b'$ means that $b$ is false or $b'$ is true
\item if $n,m : \Nat$, $n \leq m$ is the natural inequality on integers
\item if $\ell,\ell' : \List(S)$, $\ell \ListInf \ell'$ is the prefix order
\item if $\langle x,y\rangle,\langle x',y'\rangle : S \times T$, $\langle x,y\rangle \leq \langle x',y'\rangle$ is defined as $(x \leq x') \land (y\leq y')$
\end{itemize}
Saying they are decidable order means that there exist a term $\termt_{\leq}$ together with a $\lambda$-term $t_{\leq}$ such that
$t_{\leq} \realU (S\to S \to \Bool)(\termt_{\leq})$ and $\termt_{\leq}(\varx,\bvary) \iff \varx \leq \bvary$.
We will call those the discrete sorts.

\subsubsection{Bounded formulas}

Using boolean operations, it is straightforward that formulas of propositional logic over the atomic formulas
$t = u $ and $t \leq u$
are themselves decidables, as soon as $t$ and $u$ are typed in a sort $S$ which is discrete.

Bounded formulas are defined in a similar way as for $\Sigma_0^1$ formulas of arithmetic, but with only relativized quantification (we want to be able to access the data we quantify on).  Using the recursors of $\Nat$, $\Bool$ and $\List$, as well as projections, any bounded formula implying only quantifications on discrete sorts and atomic formulas on discrete sorts (parameters can be functions) is decidable.

For a decidable formula $\varphi(\varx^S)$, we write $\eval_\varphi$ for a term deciding $\varphi$. This is a term with witnesses that for $s \in \bS$ and $t \in \cod s$, $\eval_\varphi\ t$ realizes either
$\varphi(s)$ if it reduces to $\rtt$, or $\lnot\varphi(s)$ if it reduces to $\rff$.

\subsubsection{Binary lists}

However, for lists, the quantification $\forall \ell \ListInf \ell'$ with parameter $\ell'$ is not the one we will use. We wish to quantify for lists of length below some fixed integer. To be able to define $\forall \ell, |\ell| \leq n \implies \varphi$, we define a function $\ListEnum$ given by the binary decomposition of the number $n$. If $\IntBaseD n$ is the binary decomposition of $n$ in base $2$ as a list of booleans, then let $\ListEnum(n)$ be the list $\IntBaseD{n+1}$ in which we leave out the strongest bit $1$. The function $\ListEnum$ is a bijection from $\bN$ to $\List(\bB)$ which goes by increasing size, allowing the use of the quantification
$\forall \ell^{\List(\Bool)}, |\ell| \leq n \implies \varphi(\ell)$
by the encoding
$\forall m^{\Nat}, m \leq 2^n \implies \varphi(\ListEnum(m))$.

\subsubsection{Finite and infinite path}

Given a function $\alpha : \Nat \to \Bool$ and a number $n$, we write $\restr \alpha n : \List(\Bool)$ for the list of the $n$ first values of $\alpha$. Conversely, given a list $\ell : \List(\Bool)$, we write $\ell0^\infty$ for the function $\Nat \to \Bool$ which associates $\ell_i$, the $i$-th value of $\ell$, to $i < |\ell|$, and $0$ to any $i \geq |\ell|$.

\subsubsection{Predicate given a bar}

We will now define the term realizing $\FT$.
Fix a monotone predicate $B : \List(\Bool) \to \Prop$, \textit{i.e.} such that
$\forall \ell, \ell'^{\List(\Bool)}, \ell \ListInf \ell' \implies B(\ell) \implies B(\ell')$.
A bar for this predicate is a realizer (in some reduction context $\enviro$)
$b \realP{\enviro}{} \forall \alpha^{\{\Nat \to \Bool\}}, \exists \varn^{\{\Nat\}}, B(\restr \alpha \varn)$.
Suppose given such a bar $b$.

By the definition of realizing $\exists \varn^{\{\Nat\}}$, for any $\alpha \real \Nat \to \Bool$, we can retrieve
\[\pi_1(b(\alpha))\real \Nat(\varn)\quad\text{such that}\quad \pi_2(b(\alpha))\real B(\restr \alpha \varn)\]
To lighten the notations, we write $\restr\alpha b$ for $\restr{\alpha}{\pi_1(b(\alpha))}$, which is thus a realizer of some list $\ell \in \List(\Bool)$ coming with a realizer of $B(\restr \alpha b)$.

Remark that if $\restr \alpha b\ListInf\ell$, then by the realizer of the monotonicity of $B$ and the fact that $B(\restr \alpha b)$, we can deduce (in the realizability sense) that $B(\ell)$ holds.

Our goal is to construct a monotone subset $C\subseteq B$ which is decidable. For this, it suffices to find a bounded formula such that any $\ell$ satisfying this formula is in $B$. From the previous remark, we only need to show that if $C(\ell)$, then there is a prefix of $\ell$ of the form $\restr\alpha b$.

We then use this with a bounded quantification: we enumerate every list $\ell$ and, each time, add to $C$ the list $\restr{\ell0^\infty} b$ and every extension, as long as those extensions are of size lower than $\ell$. This can also be rewritten as follows: given a list $\ell$, checking whether $\ell \in C$ amounts to checking whether there exists a list $\ell'$ of size lower than $|\ell|$ such that $\restr{\ell'0^\infty}{b}\ListInf \ell$.

This automatically gives a term
\[C_b(\ell) ~~\defeq~~ \eval_{\exists \ell'^{\{\List(\Bool)\}}, |\ell'| < |\ell| \land \restr{\ell'0^\infty} b \ListInf \ell}\,\ell\]
Now, we define the following predicate
\[C'_b(n) ~~\defeq~~ \eval_{\forall \ell^{\{\List(\Bool)\}}, |\ell| = n \implies C(\ell)}\, n\]
$C'$ is decidable as $C$ is and the quantification is bounded. If $C'(n)$ is realized, then $n$ is a uniform bound for $C$, hence for $B$. Thus, the term we construct is an unbounded search to find a $n$ satisfying $C'_b(n)$. Let $Y \defeq \lambda f.(\lambda x.f\;(x\;x))(\lambda x.f\;(x\;x))$, we define
\[n_{C_b} ~~\defeq~~ Y(\lambda f.\lambda n.\rec_{\Bool}\;n\;(f\;(S\;n))\;C'_b(n))\]

\begin{remark}\label{rmk:termin_FT}
  By computing reduction, we see that $n_{C_b} n \redRT n$ if $C'_b(n)$ holds, and that otherwise $n_{C_b} \redRT n_{C_b}\;(n+1)$.
  Hence, either $n_{C_b}\;0$ runs infinitely many steps, and for every $n$, $C'_b(n)$ is false (meaning that there exists $\ell_n \notin C$ of size $n$) or $n_{C_b} 0 \real \Nat$ and it is a uniform bound.
\end{remark}

\subsection{Fan Theorem is realized}

Before proving that $\FT$ is realized, a continuity lemma is needed.

\begin{lemma}[Continuity]\label{lem:continuity}
  Let $\enviro\in\Oracle$ be a reduction context and $t \in \Lambda$ be a term such that
  \[t \realP{\enviro}{} (\Nat \to \Nat) \to \Nat\]
  Then for any $\alpha \realP{\enviro}{} \Nat \to \Nat$, there exists $m\in \bN$ such that
  \[\forall (\beta \realP{\enviro}{} \Nat \to \Nat), (\forall i < m, \beta\;\overline i \eqredE \alpha\;\overline i) \implies t\;\beta \eqredE t\;\alpha\]
\end{lemma}
\begin{proof}

 By hypothesis, we know that $t\;\alpha \redERT \overline n$ for some $n \in \bN$. By confluence, it is possible to chose any reduction strategy which is normalizing. In particular, we can choose the leftmost reduction strategy:
  $t\;\alpha \stratETP l \overline n$.
  Without loss of generality, we assume $t$ to be of the form $\lambda x.u$ as $t$ will reduce to such a term, given it realizes a function and, applied to $\alpha$, returns a value.

  Thus, we are left to prove the result with $t[\alpha/x] \stratETP l \overline n$. By induction on the number of reduction steps, we prove that there exists modulus $m$ such that for all $\beta$ such which agrees on the prefix $\restr \alpha m$, then  $t[\beta/x] \stratETP l \overline n$. Let us proceed by case analysis on the first step reduction:
  \begin{itemize}
  \item the redex can be outside $\alpha$, meaning that there is $u$ such that $t[\alpha/x] \stratE l u[\alpha/x]$, then $t[\beta/x] \stratE l u[\beta/x]$ for any $\beta$. Using the induction hypothesis, the result follows.
  \item the redex can involve $\alpha$. In this case, because of the reduction strategy, we find a right context $E[\;]$ and a term $u$ such that
    $t[\alpha/x] = E[\alpha\;u[\alpha/x]][\alpha/x]$.

    By regrouping reductions, we only focus on the inner term, namely $\alpha\;u[\alpha/x]$: the induction hypothesis will be applied to the resulting term because $\alpha\;u[\alpha/x]$ reduces at least once. Let $v \defeq u[\alpha/x]$.
    We claim that $v \redERT \overline i$ for some $i \in \bN$. Indeed, we can assume without loss of generality that $\alpha$ does not reduce on a term which does not realizes $\Nat$: it suffices to replace the term $\alpha$ with the term
    $\rec_{\Nat}\;(\alpha\;0)\;(\lambda n\;x. \alpha(S\;n))$
    to have a function which still realizes $\Nat \to \Nat$ but no longer reduces on terms which do not realize $\Nat$.

    Thus, $v \redERT \overline i$, which implies that $\alpha\;v \redERT \alpha \;\overline i$, but then $\alpha\;\overline i \redERT \overline{\alpha(i)}$ so, in the end,
    $\alpha\;v \redERT \overline{\alpha(i)}$ and (by confluence)
    $\alpha\;v \stratETP l \overline{\alpha(i)}$.

    Now, by induction hypothesis, we find a prefix $\restr\alpha m$ such that for any $\beta$ with this prefix, $E[\overline{\alpha(i)}][\beta/x] \stratETP l \overline n$ and $u[\beta/x] \stratETP l \overline i$. If $i>m$, we can strengthen the condition by considering $i$  and the longer prefix $\restr \alpha i$. Then, for $\beta$ with this prefix:
    \[t[\beta/x] = E[\beta\;u[\beta/x]][\beta/x] \redERT E[\beta\;\overline i][\beta/x]\stratETP l E[\overline{\alpha(i)}][\beta/x]\stratETP l \overline{n}\]

  \end{itemize}

  Thus, by induction, we deduce that there exists such a prefix.
\end{proof}

Using this lemma and the $\lambda$-terms from the previous subsection, we can now realize $\FT$.

\begin{theorem}[Realization of Fan Theorem]\label{thm:FT}
   The exists a term $\mathsf{fan}$ such that $\mathsf{fan}\realU \FT$.
\end{theorem}

\begin{proof}
  Let us prove that there exists a term $t_0$ such that $\mathsf{fan} \defeq \lambda b. \langle n_{C_b}\;0 , t_0\rangle \realU\FT$. Let $\enviro\in\Oracle$ be a reduction context of length $m$ and
  \[b \realP{\enviro}{} \forall \alpha^{\{\Nat \to \Bool\}}, \exists n^{\{\Nat\}}, B(\restr \alpha n)\]
  for some function $B : \List(\bB) \to \SAT$ closed by extension. By saturation, it suffices to show that
  $\langle n_{C_b}\;0 , t_0\rangle \realP{\enviro}{} \exists n^{\{\Nat\}}, \forall \alpha^{\{\Nat \to \Bool\}}, B(\restr\alpha n)$
  but, from \Cref{rmk:termin_FT}, we already know that $n_{C_b}\;0$ either reduces to an integer or diverges.  If it reduces to an integer, then this integer is a uniform bound for $C$, but as $C \subseteq B$, it follows that $n_{C_b}\;0$ is a uniform bound for $B$ as well.
  Assuming that $n_{C_b}\;0$ indeed reduces to an integer $n_0$, let us describe how to implement a term $t_0$ such that $t_0 \realP{\enviro}{} \forall \alpha^{\{\Nat \to \Bool\}}, B(\restr \alpha {n_0})$. Let $\alpha:\Nat\to\Bool$ be any function realized by a code $e_\alpha$. By definition of $n_{C_b}$, in particular $C(\restr \alpha {n_0})$ holds. This means that during the enumeration, the algorithm found a list $\ell'$ such that $|\ell'|<n_0$ and $\restr {\ell'0^\infty} b \ListInf \restr \alpha {n_0}$.
  In particular, $\pi_2\,(b\,({\ell'0^\infty})\realP{\enviro}{}B(\restr {\ell'0^\infty} b)$, and we finally obtain a realizer of $B(\restr \alpha {n_0} )$ using that $B$ is monotone. Using again a fixpoint and an enumeration of lists to find $\ell'$, this mechanism can indeed be implemented by a term $t_0$ which only depends on $b$.

  Now, suppose $n_{C_b}\;0$ diverges. This means that for any $n \in \bN$, there exists some word $w_n \in \bB^\star$ such that $\lnot C(w_n)$. By applying Weak König's Lemma (in our meta-theory), we find an infinite path
  $\alpha : \bN \to \bB$
  such that for all $n \in \bN, \lnot C(\restr \alpha n)$. We now enrich our reduction context with this alpha:
  $\enviroT \defeq \enviro \smallfrown \alpha$,
  so that $\oracle_m \realP{\enviroT}{} (\Nat \to \Bool)(\alpha)$. By definition of $b$, we know that
  $b\;\oracle_m\realP{\enviroT}{} \exists n^{\{\Nat\}}, B(\restr \alpha n)$,
  which we can destruct as some $n \in \bN$ such that
  $\pi_1\;(b\;\oracle_m) \redRTP{\enviroT} n$ and $\pi_2\;(b\;\oracle_m)\realP{\enviroT}{} B(\restr \alpha n)$.
  Using \Cref{lem:continuity}, we can find an index $p\in \bN$ such that
  \[\forall (\beta \realP{\enviroT}{} \Nat \to \Bool), (\forall i < p, \beta\;\overline i \redRTP{\enviroT} \overline{\alpha(i)}) \implies \pi_1(b\;\beta) \redRTP{\enviroT} n\]

  Let $M \defeq \max(n,p)$.
  By continuity, we know that $\pi_1\;(b\;(\restr \alpha M 0^\infty)) \redRTP{\enviroT}{} n$, so when computing $C_b\;(\restr\alpha M)$, there exists a list $\ell$ of length $\leq M$ such that $\restr\alpha{{\pi_1\;(b\;\ell 0^\infty)}}$ is a prefix of $\restr{\alpha}{M}$, so $C(\restr{\alpha}{M})$ is realized. But by hypothesis, $\lnot C(\restr{\alpha}{M})$; hence a contradiction.

  This means that there is no case in which $n_{C_b}\,0$ diverges, so
  \[\langle n_{C_b}\;0 , \lambda \alpha.\pi_2 \,(b\, \alpha)\rangle \realP{\enviro}{} \exists n^{\{\Nat\}}, \forall \alpha^{\{\Nat \to \Bool\}}, B(\restr\alpha n)\qedhere\]

\end{proof}

Not only does the model satisfy $\FT$, but it also refutes $\WKL$. By this, we mean that $\WKL\notin\ThRealU$, making our model a separating model between the two principles.

To prove that $\WKL$ is not realized, we use the Kleene tree \cite{Kleene1953-KLERFA-3} construction (which can be relativized without issue). This tree is a standard construction in computability theory: it is a decidable tree which is infinite but has no computable infinite path. In the case of our model, every realized function in a context $[f_1,\ldots,f_p]$ is $f_1-\cdots-f_p$-computable, and the Kleene tree construction can be relativized, giving a $f_1-\cdots-f_p$-computable infinite tree with no $f_1-\cdots-f_p$ infinite path. Hence, in every context $\enviro$, there is no $t$ such that $t\realP{\enviro}{} \WKL$.

\begin{theorem}
  For every $\enviro \in \Oracle$, $\WKL\notin \ThReal{\enviro}$, hence $\WKL\notin \ThRealU$.
\end{theorem}

\section{A robust interpretation of the Fan Theorem}
\label{s:robust}
The realizability model developed in \Cref{s:FT} relies on the ideas
of Lubarsky and Rathjen's work \cite{LubRat13} to prove $\FT$.
For the argument in this proof to work, the two main conditions that emerge are
\begin{itemize}
\item a notion of continuity for the individuals realized by a code,
\item having a Kripke-style notion of future worlds in which, given a tree $T$ at some world $\enviro$,
there exists a future $\enviroT$ in which a path in $T$ can be computed.
\end{itemize}
We shall now emphasize the robustness of this approach: we show that the interpretation
is actually independent of the particular choice of a computational system as long as these conditions are satisfied.
To that end, we will use the notion of \emph{evidenced frames} introduced in \cite{CohMiqTat21}.
Evidenced frames (which we will shorten as EF) are combinatorial structures encompassing
the notion of a realizability model:
roughly speaking, an EF is a triple $( \Phi, E, \relEFdot )$
where $\Phi$ is a set of formulas describing the set of truth values,
~$E$ is a set of evidences describing the realizers,
and the relation $\relEFdot$ is akin to the logical inequality $\infSAT$
where the witness is made explicit.
In particular, it has the advantage of allowing one to abstract away
from the implementation details to show that any computational system satisfying
some specifications (\emph{e.g.}, memoization features) will induce a realizability model
satisfying the expected logical principles (\emph{e.g.}, countable choice~\cite{CohMiqTat21}).
In this section, we therefore seek for a general way to state the two conditions above
(as well as a few others which will arise later) using EFs.

In contrast with previous works using EFs~\cite{CohMiqTat21,GarMiq23,CohGruKirMiq25EffHOL,
CohGruKirMiq25mca}, where concrete structures used to define realizability interpretations
(\textit{e.g.}, monadic combinatorial algebras) are proven to induce an EF,
here we will rather focus only on EFs:
the concrete structure we study will be introduced as an additional structure
over EFs.

This section ends with the statement of \Cref{thm:main}, which is a more abstract
variant of \Cref{thm:FT}: in this version, the realizability structure realizing $\FT$ can have realizers of any form ($\lambda$-terms, Turing machines\ldots) as long as it gives an implementation of integers with its recursor, satisfies the two conditions mentioned above for the argument to work,
plus two additional technical conditions.

\subsection{The induced Evidenced Frame}
\label{s:EF}

We first recall the definition of an Evidenced Frame~\cite{CohMiqTat21}.

\begin{definition}[Evidenced Frame]\label{evidenced-frame}
An \emph{evidenced frame} is a triple $\EFE = \left( \Phi, E, \relEFdot \right)$, where $\Phi$ is a set of propositions,~$E$ is a set of evidence, and~\mbox{$\relEF{e}{\phi_1}{\phi_2}$} is a ternary evidence relation on $E \times \Phi \times \Phi$,
along with the structure captured in~\Cref{tab:EF}.

\end{definition}
\begin{figure}[t]
\centering

\resizebox{\textwidth}{!}{
\begin{tabular}{|l|l|l|l|}
\hline
\textbf{} & \textbf{Logical Const.} & \textbf{Program Const.} & \textbf{Evidence Relation} \\
\hline
\emph{Reflexivity} &  & $\witID \in E$ & $\relEF \witID \varphi \varphi$ \\
\hline
\textit{Transitivity} &  & $\witComp{}{} \in E \times E \to E$ & $\relEF\witx{\varphi_1}{\varphi_2} \implies \relEF\wity{\varphi_2}{\varphi_3} \implies \relEF{\witComp\witx\wity}{\varphi_1}{\varphi_3}$ \\
\hline
\textit{Top} & $\!\top \!\in\! \Phi$ & $\witTop \in E$ & $ \relEF\witTop\varphi\PropTop$ \\
\hline
\textit{Conjunction} & $\PropAnd \!\in\! \Phi \!\times\! \Phi \!\to\! \Phi$ &
\makecell[l]{
$\witPairDot \!\in\! E \!\times\! E \!\to\! E$ \\
$\witFst, \witSnd \in E$
} &
\makecell[l]{
$\relEF{\witx_1}\psi{\varphi_1} \implies \relEF{\witx_2}\psi{\varphi_2}\implies \relEF{\witPair{\witx_1}{\witx_2}}\psi{\PropAnd{\varphi_1}{\varphi_2}}$
\\ $\relEF\witFst{\PropAnd{\varphi_1}{\varphi_2}}{\varphi_1}  \qquad \relEF\witSnd{\PropAnd{\varphi_1}{\varphi_2}}{\varphi_2}$
}
\\
\hline
\makecell[l]{\textit{Universal}\\\textit{Implication}} & $\PropImpl{}{\,}\in \Phi \times \powerset(\Phi) \to \Phi$ &
\makecell[l]{\hbox{$\witLam{} \!\in\! E \!\to\! E$} \\ $\witEval \in E$} &
\makecell[l]{
 $(\forall \varphi \in \vec \varphi,\ \relEF\witx{\PropAnd{\varphi_1}{\varphi_2}}\varphi)
 \implies \relEF{\witLam\witx}{\varphi_1}{\PropImpl{\varphi_2}{\vec{\varphi}}}$\\
    $\forall \varphi \in \vec{\varphi},\ \relEF{\witEval}{\PropAnd{(\PropImpl{\varphi_1}{\vec\varphi})}{\varphi_1}}\varphi$
}
\\
\hline
\end{tabular}
}
\caption{Evidenced Frame constructs, where $\vec{\varphi}\in\powerset(\Phi)$ and the evidence relations are universally quantified.}
\label{tab:EF}
\end{figure}
As we want to generalize the argument of \Cref{thm:FT} to Evidenced Frames,
we first show that the model we defined indeed induces one. As a corollary,
this shows besides that our model also gives rise to a tripos and a topos~\cite{CohMiqTat21}.

\begin{proposition}\label{prop:EF_notre}
  We define $E \defeq \Lambda$ and $\Phi \defeq \SAT$, together with the relation
  \[\relEF t {\varA}{\varB}\defeq \forall \enviro \in \Oracle, \forall u \in \termAE, tu \in \termBE\]
  Then the triple $(\Phi,E,\relEFdot)$ is an evidenced frame.
\end{proposition}

\begin{proof}
Observe that $\varA \infSAT \varB$ is exactly the proposition $\relEF t {\varA}{\varB}$
for which we erase the witness $t$.
 The different components are thus defined by using the structure of $\SAT$ (but taking care of evidences provided
 by the expected $\lambda$-terms),
 which is a Heyting pre-algebra with intersection,
 and those properties (including the \Cref{rmk:inclusion})
 suffice to show that $\EFSAT$ is an Evidenced Frame.
 As an example, the conjunction function is simply provided by
$\PropAndDot \defeq \cdot \landSAT \cdot$ while
the pairing function is defined by $\witPair t u \defeq \lambda x. \langle t\;x,u\;x \rangle$
    together with $\witFst \defeq \pi_1$ and $\witSnd \defeq \pi_2$.
It is then easy to check that these definitions satisfy the necessary rules for the evidence relation $\relEFdot$.
\end{proof}

\begin{remark}\label{rmk:EFSigma}
  For any $\enviro \in \Oracle$, it is possible to construct the Evidenced Frame $\EFSATE$ where
  \[E \defeq \Lambda \quad~ \Phi \defeq \left\{\left.\varA\in\prod_{\enviroT \supOr \enviro} \SATP\enviroT\right\vert \forall \enviroT, \enviroTT\supOr \enviro, \enviroT \infOr \enviroTT \implies \termA{\enviroT} \subseteq \termA{\enviroTT} \right\}\]
  and with the same functions and evidenced.
\end{remark}

From our definition, the second sanity check to do is to show that for any proposition $\vdash\varphi : \Prop$ in HOL,
$t \realU \varphi$ if and only if $\relEF{\lambda\_.t}{\top}{\realF{\varphi}}$.
The proof is by induction on $\varphi$, and is mostly straightforward.

\subsection{A robust generalization of the proof}
\label{s:generalization}

We will now generalize our proof of $\FT$ by abstracting its core over the
abstract framework provided by evidenced frames.
Scrutinizing the argument in the proof of \Cref{thm:FT},
besides the whole Kripke-like structure of our model,
we identify the following key ingredients:
\begin{enumerate}
\item The realizability model accounts at least for system T functions (for instance,
encodings allow one to talk about functions $\List(\Nat) \to \Bool$).
\item A function $f$ realized in some context $\enviro$ can be applied to an argument $x$ realized in some extension of the context, $\enviroT \supOr \enviro$, where $x$ is possibly non realized in $\enviro$.
\item The functions $(\Nat \to \Nat) \to \Nat$ are continuous, in the sense that for any function $f : (\Nat \to \Nat) \to \Nat$ and $\alpha : \Nat \to \Nat$ with a code, there exists a modulus $n$ such that $\forall \beta, \restr\alpha n = \restr \beta n \implies f(\alpha) = f(\beta)$.
\item Realizers can do an unbounded search,
as long as the meta-theory can prove that the search will terminate.
\end{enumerate}

A first step to the generalization is to account for the Kripke semantics we used in our model.
In fact, the category semantic way of giving a Kripke model is to consider a category $\bC$,
a preordered set $(W, \leq)$ and to give a functor $F : W \to \bC$.
This gives a guideline for our generalization: we construct a well-designed category for our work,
where morphisms preserve the information we expect, and consider a functor from a preorder to such a category.

\subsubsection{Evidenced frames with data types}
Observe that the functions which the former conditions refer to
are actually individuals witnessed by codes in our model.
Technically, this was handled by means of HOL-terms of the appropriated sorts
and the relativization predicate $\sortPred{\termt}$.
Again, we would like to maintain the distinction between terms witnessing individuals (the \emph{data types})
and realizers for formulas.
Therefore, we extend the definition of evidenced frames to account for data types:
those are evidenced frames for which we explicitly add a representation of $\bN$.
This can be seen as taking an evidenced frame $\EFE$
and pulling back from its category of assemblies a natural number object.
For this definition, as we want at least system T functions,
we also require an encoding (which is the one we expect for assemblies)
of functions, and thus a minimal system T types syntax.

\begin{definition}[Evidenced Frame with data types]
  An evidenced frame with data types (EFdata, for short),
  is a tuple $(\Phi,E,\relEFdot, \cod \cdot, e_0, e_S, e_{\rec})$ where:\vspace{-1em}
  \begin{multicols}{2}
  \begin{itemize}
  \item $(\Phi,E,\relEFdot)$ is an evidenced frame.
  \item $\cod \cdot : \bN \to \Phi$ is an encoding function. 
  \item $\relEF{e_0}{\top}{\cod 0}$
  \item for all $n \in \bN$, $\relEF{e_S}{\cod n}{\cod{n + 1}}$
  \end{itemize}
  \end{multicols}
  \vspace{-1.2em}
  \begin{itemize}
     \item for all functions $f : \bN \to \Phi$,
    \[\relEF{e_{\rec}}{\top}{\PropImpl{f(0)}{\PropImpl{\left(\prod_{n \in \bN}\PropImpl{\cod n}{\PropImpl{f(n)}{f(n+1)}}\right)}{\prod_{n \in \bN} \PropImpl{\cod n}{f(n)}}}}\]
  
  \end{itemize}
\end{definition}

\begin{remark}
  For any $n \in \bN$, $\cod n$ is realized by $S^n 0$. Also, any system T definable function is realized by the naturally associated term: we can define the encoding of a system T type $T \to U$ by $\cod f \defeq \prod_{x \in T} \PropImpl{\cod x}{\cod{f(x)}}$.
\end{remark}

To construct the category of EFdatas, we also need to define morphisms.
The notion of morphism we introduce is only intended to state a correct generalized version
of \Cref{thm:FT}, they are (very) strict morphisms which preserve every construction
(they preserve the evidences, the functions on propositions, \textit{etc.})
and are not to be considered as the natural notion of morphism for EFdata.
For example, EF morphisms as defined in \cite{CohMiqTat21} do not require
the constructions and morphism to commute on the nose.

\begin{definition}[Strict EFdata morphism]
Let $\EFE_1,\EFE_2$ be two EFdata (each component of which will be written respectively $E_1,\Phi_1,\ldots$ and $E_2,\Phi_2,\ldots$).
A strict morphism of EFdata is the data of two functions $F_{\Phi} : \Phi_1 \to \Phi_2$ and $F_E : E_1 \to E_2$ (we will just write $F$) commuting with every constructor of an EFdata, that is :
\begin{multicols}{2}
  \begin{itemize}
  \item $\relEF{e}{\varphi}{\psi} \implies \relEF{F(e)}{F(\varphi)}{F(\psi)}$
  \item $F(\PropTop_1) = \PropTop_2$ ~and~ $F({\witTop}_1) = {\witTop}_2$
  \item $F({(\PropAnd \varphi \psi)}_1) = {(\PropAnd {F(\varphi)} {F(\psi)})}_2$
  \item $F({\witPair e {e'}}_1) = \witPair{F(e)}{F(e')}_2$
  \item $F({\witFst}_1) = {\witFst}_2$ ~and~ $F({\witSnd}_1) = {\witSnd}_2$
  \item $F({(\PropImpl{\varphi}{\vec\psi})}_1) = {(\PropImpl{F(\varphi)}{\{F(\psi)\mid \psi \in \vec \psi\}})}_2$
  \item $F({\witEval}_1) = {\witEval}_2$ \,and\, $F({\witLam e}_1) = {\witLam{F(e)}}_2$
  \item $F({e_{0}}_1) = {e_{0}}_2$, $F({e_{S}}_1) = {e_S}_2$ ~~and $F({e_{\rec}}_1) = {e_{\rec}}_2$
  \item $F_{\Phi}({\cod n}_1) = {\cod n}_2$
  \end{itemize}
\end{multicols}
\noindent where the rules hold for all $\varphi,\psi,\chi\in\Phi_1$,$\vec\varphi\in\powerset(\Phi_1)$, $\witx,\wity\in E_1$, $n\in\bN$.

\end{definition}

With this notion of morphism, we can formalize the \emph{future world} notion by taking
a preorder $\bC$ and constructing a functor $\bC \to \CatEFData$.
This makes it easy to define the condition that in any world and infinite binary tree $T$
at this world, there is a future in which a path in $T$ exists.

To generalize our argument in the setting of EF, we need some computational conditions. To begin with, we need to

have a strong notion underlying the quantifier $\exists$, that we call strong existential. The strong existential allows one to use a proof of $\exists x, \varphi$ to extract an object $a$ such that $\varphi$ is true on $a$. In the presence of effects, and even more so with classical logic,
the witness used to prove $\exists x, \varphi$ can be impossible to retrieve, making
this strong existential not realized \cite{Herbelin05}.
The strong existential is thus a natural condition: when taking the relativized version of $\exists$, we expect the proof to be able to give an explicit witness by its code, and strong existential ensures that this code of witness indeed retrieves the witness.
\begin{definition}[Strong existential]
  An EFdata is said to have strong existential if there is an evidence $e$ such that for any system T type $\tau$ and any function $\varphi(-) : \tau \to \Prop$ there exists $a \in \tau$ such that
  $\relEF{e}{\exists x^\tau, \cod x \land \varphi(x)}{\cod a \land \varphi(a)}$.
\end{definition}

\subsubsection{Continuity}
Now, we formalize the continuity condition in the setting of EFdatas.
Continuity in computable systems is a well-studied notion, for which a wide literature exists especially
in constructive settings \cite{TroelstraVanDalen,Ishihara92,vanOosten11PCAFun,Escardo13,BaiEtAl25}.
For the purpose of this work, we will only consider the following (weak) version of continuity.

\begin{definition}[Continuity]
  Let $(\Phi,E,\relEFdot, \cod\cdot, e_0,e_S,e_{\rec})$ be an EFdata. This EFdata is said to have continuity if
  \begin{multline*}
    \forall f : (\bN \to \bN) \to \bN, \forall \alpha : \bN \to \bN, \forall \relEF{t}{\top}{\cod f},
    \\\forall \relEF{u}{\top}{\cod \alpha}, \exists n \in \bN,
    \forall \beta:\bN\to\bN,\restr \alpha n = \restr \beta n \implies f(\alpha) = f(\beta)
  \end{multline*}
\end{definition}
\begin{example}
Instead of oracles $\oracle_n$ interpreting functions $\bN \to \bN$, we could add as an oracle a program $\oracle$ such that $\oracle\;t$ reduces to $\rtt$ or $\rff$ depending on whether $t$ (weakly) terminates or not, supposing $t$ is closed and does not contain $\oracle$. In this case, it is possible to realize the function deciding if a path $\alpha : \bN \to \bB$ is the constant path $0$ by reading each bit of $\alpha$ until its first $1$. This function is not continuous, so the realizability model we could build on this computational system does not have continuity. For most reasonable computational systems not adding non computable higher-order function and without \texttt{quote} instruction, continuity is satisfied.
\end{example}

\subsubsection{Unbounded search}

Another principle that is used in \Cref{thm:FT}, but not necessarily realized in an arbitrary EF, is the ability to conduct an unbounded search. To find the uniform bound, we use a fixpoint akin to the $\mu$ operator from \cite{Kleene1943}. This is a reasonable assumption: for instance, every PCA implements unbounded search thanks to the fixpoint combinator $Y$.

\begin{definition}[Unbounded search]
  An EFdata is said to have unbounded search if there exists $e$ such that, for any $f : \bN \to \bN$ having at least one zero,
  \[\relEF{e}{\cod f}{(\exists (n : \bN), \cod n \land f(n) = 0)}\]
\end{definition}
\begin{example}
Typed realizability settings based on the $\lambda$-calculus or any other computational system where all realizers have to be
terminating would forbid such unbounded search,
but extension to PCF or untyped settings naturally allow for such an operator.
\end{example}

\subsubsection{The robust theorem}
We can now state our generalized theorem about $\FT$. The conditions are the one introduced above, but they are not needed to be satisfied in every world. In the proof of \Cref{thm:FT}, there are two worlds: the one from which we get the bar, and the one in which we get the path avoiding $C(b)$. The continuity and strong existential only need to be satisfied in the latter and, up to going to an even further future, can be checked only on a dense set of worlds. The unbounded search is used on the base world (the one containing our model), which is the only use of this hypothesis.
As for \Cref{thm:FT},
we implicitly assume a classical meta-theory satisfying \WKL,
which is in line with the standard approach in realizability to show the validity
of realizer by assuming a principle equivalent in the meta-theory.
\begin{theorem}\label{thm:main}
  Let $\EFE$ be an EFdata with unbounded search. Let $(W,\leq,\bOne)$ be an ordered set with lower bound $\bOne$ and $F : W \to \CatEFData$ be a functor such that $F(\bOne) = \EFE$. If the following conditions are satisfied:
  \begin{itemize}
  \item there is a dense subset $W' \subseteq W$ such that for any $w \in W', F(w)$ has continuity and strong existential.
  \item for any $w \in W$, function $B : \List(\bB) \to \bB$ with an infinite path
  and a code in $w$, there is an element $w' \geq w$,
  a code $e_\alpha$ of an infinite path $\alpha$ in $B$
  and a code $e \in E_{w'}$ such that for any $n \in \bN$,
  $\relEF{e}{\cod n}{\restr \alpha n \in B}$
  \end{itemize}
  then $\EFE \real \FT$.
\end{theorem}

\begin{proof}
  We apply the proof of \Cref{thm:FT} in the general setting. To make the proof easier to read, we consider the types $\Bool$ and $\List(\Bool)$, as they can be encoded inside integers and the usual manipulations can be simulated on the encodings.

  The proposition we want to prove is that there exists $\witx \in E$ such that for any predicate $B : \List(\Bool) \to \Phi$ closed by extension,
  \[
    \witx\real (\forall \alpha^{\{\Nat \to \Bool\}}, \exists n^{\{\Nat\}}, \restr \alpha n \in B) \implies
    \exists n^{\{\Nat\}}, \forall \alpha^{\{\Nat \to \Bool\}}, \restr \alpha n \in B
  \]

  We assume there is $b$ witnessing the bar on $B$, and the definition of $C(b)$ from it is system T defined: this ensures that we can define the same function using the witnesses $\witZ,\witS,\witRec$. In the definition of $n_{C(b)}$, we cannot define the fixpoint by itself, but we can define the function $C'_b$ which, for any $n$, computes whether every $\ell \in \List(\Bool)$ of size $n$ is inside $C(b)$. This function has a code $e_{C'_b}$.

  By hypothesis, the evidenced frame has unbounded search, so we can apply it to $\lnot \circ C'_b$ (because we search for a $n$ such that $C'_b(n) = 1$). Combining it with the code $e_{C'_b}$, this gives an evidence of a uniform bound $n_0$. By a similar reasoning, we can mimic the definition of $t_0$ (in the proof of \Cref{thm:FT}).
  Thus, all that is left to prove is that $\lnot \circ C'_b$ indeed has a $0$.

  Suppose that $C'_b(n) = 0$ for any $n$. This means that for any $n \in \bN$, there is a list of size $n$ avoiding $C$. Using Weak König's Lemma on $\overline{C}$ the complement of $C$ (which is a tree), we find a path $\alpha : \bN \to \bB$ such that $\restr \alpha n \notin C$ for any $n \in \bN$. By hypothesis on our functor $W \to \CatEFData$, we find $w' \in W$ and a code $e_\alpha \in \cod \alpha$ in $w'$. By the other hypothesis, we can assume (up to going to a future world) that $F(w')$ has continuity.

  Let $g$ be the morphism from $\EFE$ to $F(w')$. By construction of morphisms, we have
  \[g(b)\real g(\forall \alpha^{\{\Nat \to \Bool\}}, \exists n^{\{\Nat\}}, \restr \alpha n \in B)\]
  but as $g$ commutes with $\cod -$, with $\implies$, and with quantification $\forall$, we deduce that
  \[g(b)\real \forall \alpha^{\{\Nat \to \Bool\}}, \exists n^{\{\Nat\}}, \restr \alpha n \in g(B)\]
  hence, $g(b) e_{\alpha} \real \exists n^{\{\Nat\}}, \restr \alpha n \in g(B)$. Using the fact that $g(b)$ is a code of a function $(\bN \to \bN) \to \bN$, we can apply continuity to find $m$ such that $\restr \alpha m = \restr \beta m \implies g(b) \alpha = g(b) \beta$ for any $\beta : \bN \to \bN$ with a code. This means that we can apply the same argument as in \Cref{thm:FT} to have a contradiction~: taking $M$ the maximum of this $m$ and of the encoded $n^{\{\Nat\}}$ by $g(b) e_{\alpha}$ (that we can take by strong existential), we get $\restr \alpha M \in C(b)$, which is contradicting the fact that $\alpha$ always avoids $C(b)$.
\end{proof}

\begin{remark}
  In fact, while the previous proof mimics the proof of \Cref{thm:FT}, it should even be possible to weaken the hypotheses. Indeed, in the proof, we only need that infinite computable trees with a code inside $\EFE$ have a future in which there is an infinite path (with a code).
\end{remark}

\subsection{Application, limitations}
\label{s:application}
Having \Cref{thm:main} at hands, we give examples of realizability models satisfying the conditions (and thus, realizing $\FT$):

\begin{itemize}
\item The first example is the one given before. For each $\enviro \in \Oracle$, we can define the EFdata $\EFSATE$ from \Cref{rmk:EFSigma}. For $\enviro, \enviroT \in \Oracle$ such that $\enviro\infOr \enviroT$, we have a morphism of EFdata given by inclusion. For each $\enviro$, the EFdata $\EFSATE$ has continuity, strong existential and unbounded search, hence the fact that it satisfies $\FT$.

\item The second example is the historical one: the second Kleene algebra $K_2$ \cite{Kleene1965} satisfies the premises. The preorder is the trivial one, with only one element. Continuity is by definition of the PCA (it is the set of continuous functions $(\bN \to \bN) \to \bN$), unbounded search can be defined for any PCA by encoding the combinator $Y$ in combinatory logic. Any function $\bN \to \bN$ has a code, hence the condition that a path exists for any decidable tree encoded. Finally, strong existential is true for intuitionistic PCAs. We thus find back the usual result that $K_2$ satisfies $\FT$.

\item A third example is the model we based our generalization on: the model by Lubarsky and Rathjen \cite{LubRat13}.
\end{itemize}

Observe that the existence of a path in a possible future is essential. For example, taking the realizability model given by $\SATE$, with local computation at some context $\enviro\in\Oracle$, the model does not realize $\FT$. To see this, consider the Kleene tree relativized to $\enviro$-computable functions. For any $\enviro$-computable path, given by a code $e$, we can simulate $e$ for increasing time duration until the finite path gets out of the tree, which will always happen because the infinite path in the Kleene tree are all uncomputable. This thus gives a bar for the Kleene tree, but this bar cannot be uniform as the length of lists in this tree is unbounded.

Finally, we advocate that the restriction of working on EFdatas instead of just EF is not a limitation in practice.
To see this, take an EF $(E,\Phi,\relEFdot)$. Using the UFam construction \cite{CohMiqTat21,JacobsCLTT} to get a tripos, and then using the tripos to topos construction, we can describe the objects of this topos. We focus on one of its full subcategories given by the assemblies. In this category, objects are given by a set $X$ and a function $E_X : X \to \Phi$,
while morphisms $(X,E_X) \to (Y,E_Y)$ are given by a function $f : X \to Y$ and an evidence $\relEF{e}{E_X(x)}{E_Y(f(x))}$ uniform on $x \in X$.

This exactly corresponds to the way we define codes for system T types, so every construction in the EFdata can be translated inside the realizability topos. The object associated to $(\bN,\cod -)$ in the realizability topos is a natural number object (NNO) \cite{Lawvere1963}: $e_0$ defines the element $0 \in \bN$, $e_S$ defines the function $\bN \to \bN$ and $e_{\rec}$ ensures the initiality of $1+\bN \xrightarrow{[0,S]} \bN$ among the algebras for $X\mapsto 1+X$.

Hence, to get an EFdata from an EF $\EFE$, one needs to find a NNO inside the realizability topos of $\EFE$, for which the initial algebra property is assured in a uniform way (\textit{i.e.} by the same witness $e \in E$), and to pull back the associated data to make $e_0,e_S,e_{\rec}$. In practice, any realizability model with an implementation of integers (such as Church integers) possesses such an object, which is already a broad class of models.

\section{Conclusion, future work}

This article introduces a realizability model separating \FT from \WKL
based on a $\lambda$-calculus extended with oracles.

We provide a concrete realizer for \FT, which performs a naive extensive search for
a uniform bound. More importantly, we identify the key features of this realizability
interpretation that allow to satisfy \FT:
\begin{enumerate}[ (i)]
\item realizers are continuous,
\item the computational system can be extended with infinite paths
for any computable tree,
\item it accounts for strong existential,
\item it features an unbounded search.
\end{enumerate}

To support our claim that this computational interpretation is indeed robust and does not rely on other peculiarities of the underlying $\lambda$-calculus,
we formulate it in the general framework of evidenced frames.
This provides us with a result which applies to any realizability model
exhibiting those properties.
This generality implies that the computational content we outline
is explicit and is not a degenerate case of a particular model.

Besides, we know that the argument cannot work without the second property,
because the Kleene tree in the standard realizability model (with no oracle)
has a bar which is not uniform. Nonetheless, these conditions allow the
construction of models (\textit{e.g.} the one explicitly constructed in this
article) which satisfy \FT without satisfying \WKL, indicating that they are
parcimonious at least with regard to the hierarchy established in \cite{BreHer21}.

Beyond the specific case of the Fan Theorem, we advocate for a computational approach
to constructive reverse maths, and we expect that an exploration of logical principles
can be conducted by this methodology.
Especially, we believe that a reasonable answer to the problem of
finding the computational content of a logical
principle $\varphi$ should follow the same path:
\begin{itemize}
\item a general definition of computational system must be given,
and this computational system can be made into an EF
(or another general realizability framework, like implicative algebra \cite{Miquel20})
\item on this notion of computational system, we can define a condition $(a)$
such that a computational system satisfying $(a)$ always satisfies $\varphi$ in the
induced realizability model
\item among the computational systems satisfying $(a)$, we can find ones
that do not satisfy a strictly stronger principle than $\varphi$.
\end{itemize}

This methodology has been applied to $\FT$ in this article,
but can be transposed to any other logical principle:
the hierarchy of choice principles in \cite{BreHer21} is a natural
candidate, as it gives both a list of principles and a good criterion
to exhibit what strictly stronger principle we do not expect to satisfy
(namely the principles above in the hierarchy, and the classical counterpart
of intuitionistic principles).

Another interesting question arises when considering alternative versions of \FT. For example, it is possible to weaken the premise that \emph{any bar must be uniform} by only considering bars on $\Pi_0^1$ trees or on computable trees (such alternatives are considered in \cite{LubRat13}).
Is there a variation of the \Cref{thm:main} accounting for such weakenings?

\clearpage

\bibliography{bibdoi}

\begin{thebibliography}{10}

\bibitem{BaiEtAl25}
Martin Baillon, Yannick Forster, Assia Mahboubi, Pierre-Marie P{\'e}drot, and
  Matthieu Piquerez.
\newblock {A Zoo of Continuity Properties in Constructive Type Theory}.
\newblock In {\em {10th International Conference on Formal Structures for
  Computation and Deduction (FSCD 2025)}}, Birmingham, France, jul 2025.
  {Schloss Dagstuhl -- Leibniz-Zentrum f{\"u}r Informatik}.
\newblock \href {https://doi.org/10.4230/LIPIcs.FSCD.2025.9}
  {\path{doi:10.4230/LIPIcs.FSCD.2025.9}}.

\bibitem{Bauer22}
Andrej Bauer.
\newblock {Instance reducibility and Weihrauch degrees}.
\newblock {\em {Logical Methods in Computer Science}}, {Volume 18, Issue 3},
  aug 2022.
\newblock URL: \url{https://lmcs.episciences.org/9906}, \href
  {https://doi.org/10.46298/lmcs-18(3:20)2022}
  {\path{doi:10.46298/lmcs-18(3:20)2022}}.

\bibitem{BerBezCoq98}
Stefano Berardi, Marc Bezem, and Thierry Coquand.
\newblock On the computational content of the axiom of choice.
\newblock {\em JSL}, 1998.
\newblock \href {https://doi.org/10.2307/2586854} {\path{doi:10.2307/2586854}}.

\bibitem{BergerDecomposition2009}
Josef Berger.
\newblock A decomposition of brouwer's fan theorem.
\newblock {\em J. Log. Anal.}, 1, 2009.
\newblock URL:
  \url{http://logicandanalysis.org/index.php/jla/article/view/20/15}, \href
  {https://doi.org/10.4115/JLA.2009.1.6} {\path{doi:10.4115/JLA.2009.1.6}}.

\bibitem{Blot22}
Valentin Blot.
\newblock A direct computational interpretation of second-order arithmetic via
  update recursion.
\newblock In {\em LICS '22}, 2022.
\newblock \href {https://doi.org/10.1145/3531130.3532458}
  {\path{doi:10.1145/3531130.3532458}}.

\bibitem{BreHer21}
Nuria Brede and Hugo Herbelin.
\newblock { On the logical structure of choice and bar induction principles }.
\newblock In {\em 2021 36th Annual ACM/IEEE Symposium on Logic in Computer
  Science (LICS)}, pages 1--13, Los Alamitos, CA, USA, jul 2021. IEEE Computer
  Society.
\newblock URL:
  \url{https://doi.ieeecomputersociety.org/10.1109/LICS52264.2021.9470523},
  \href {https://doi.org/10.1109/LICS52264.2021.9470523}
  {\path{doi:10.1109/LICS52264.2021.9470523}}.

\bibitem{Brouwer1919}
L.E.J. Brouwer.
\newblock {\em Begruündung der Mengenlehre unabhängig vom logischen Satz vom
  ausgeschlossenen Dritten 2. Tl., Theorie der Punktmenge.}
\newblock Müller, Amsterdam, 1919.

\bibitem{CohFarTat19}
Liron Cohen, Sofia~A. Faro, and Ross Tate.
\newblock The effects of effects on constructivism.
\newblock {\em MFPS}, 347, 2019.
\newblock \href {https://doi.org/10.1016/j.entcs.2019.09.006}
  {\path{doi:10.1016/j.entcs.2019.09.006}}.

\bibitem{CohEtAl24}
Liron Cohen, Yannick Forster, Dominik Kirst, Bruno Da~Rocha~Paiva, and Vincent
  Rahli.
\newblock Separating markov's principles.
\newblock In {\em Proceedings of the 39th Annual ACM/IEEE Symposium on Logic in
  Computer Science}, LICS '24, New York, NY, USA, 2024. Association for
  Computing Machinery.
\newblock \href {https://doi.org/10.1145/3661814.3662104}
  {\path{doi:10.1145/3661814.3662104}}.

\bibitem{CohGruKirMiq25mca}
Liron Cohen, Ariel Grunfeld, Dominik Kirst, and {{\'E}}tienne Miquey.
\newblock {From Partial to Monadic: Combinatory Algebra with Effects}.
\newblock In {\em Proceedings of FSCD 2025}, volume 337 of {\em Leibniz
  International Proceedings in Informatics (LIPIcs)}, 2025.
\newblock \href {https://doi.org/10.4230/LIPIcs.FSCD.2025.14}
  {\path{doi:10.4230/LIPIcs.FSCD.2025.14}}.

\bibitem{CohGruKirMiq25EffHOL}
Liron Cohen, Ariel Grunfeld, Dominik Kirst, and {\'{E}}tienne Miquey.
\newblock Syntactic effectful realizability in higher-order logic.
\newblock In {\em 40th Annual {ACM/IEEE} Symposium on Logic in Computer
  Science, {LICS} 2025, Singapore, June 23-26, 2025}, pages 16--30. {IEEE},
  2025.
\newblock \href {https://doi.org/10.1109/LICS65433.2025.00009}
  {\path{doi:10.1109/LICS65433.2025.00009}}.

\bibitem{CohMiqTat21}
Liron Cohen, {\'E}tienne Miquey, and Ross Tate.
\newblock Evidenced frames: A unifying framework broadening realizability
  models.
\newblock In {\em LICS'21}, 2021.
\newblock \href {https://doi.org/10.1109/LICS52264.2021.9470514}
  {\path{doi:10.1109/LICS52264.2021.9470514}}.

\bibitem{CohRah23}
Liron Cohen and Vincent Rahli.
\newblock {Realizing Continuity Using Stateful Computations}.
\newblock In Bartek Klin and Elaine Pimentel, editors, {\em 31st EACSL Annual
  Conference on Computer Science Logic (CSL 2023)}, volume 252 of {\em Leibniz
  International Proceedings in Informatics (LIPIcs)}, pages 15:1--15:18,
  Dagstuhl, Germany, 2023. Schloss Dagstuhl -- Leibniz-Zentrum f{\"u}r
  Informatik.
\newblock URL:
  \url{https://drops.dagstuhl.de/entities/document/10.4230/LIPIcs.CSL.2023.15},
  \href {https://doi.org/10.4230/LIPIcs.CSL.2023.15}
  {\path{doi:10.4230/LIPIcs.CSL.2023.15}}.

\bibitem{Escardo13}
Martín Escardó.
\newblock Continuity of gödel's system t definable functionals via effectful
  forcing.
\newblock {\em Electronic Notes in Theoretical Computer Science}, 298:119--141,
  2013.
\newblock Proceedings of the Twenty-ninth Conference on the Mathematical
  Foundations of Programming Semantics, MFPS XXIX.
\newblock \href {https://doi.org/10.1016/j.entcs.2013.09.010}
  {\path{doi:10.1016/j.entcs.2013.09.010}}.

\bibitem{ForKirWeh21}
Yannick Forster, Dominik Kirst, and Dominik Wehr.
\newblock Completeness theorems for first-order logic analysed in constructive
  type theory.
\newblock {\em J. Log. Comput.}, 31(1):112--151, 2021.
\newblock \href {https://doi.org/10.1093/logcom/exaa073}
  {\path{doi:10.1093/logcom/exaa073}}.

\bibitem{FujiwaraExtensionEquivalenceBrouwers2022}
Makoto Fujiwara.
\newblock An {{Extension}} of the {{Equivalence Between Brouwer}}'s {{Fan
  Theorem}} and {{Weak K\"onig}}'s {{Lemma}} with a {{Uniqueness Hypothesis}}.
\newblock In Ulrich Berger, Johanna N.~Y. Franklin, Florin Manea, and Arno
  Pauly, editors, {\em Revolutions and {{Revelations}} in {{Computability}}},
  volume 13359, pages 115--124. Springer International Publishing, Cham, 2022.
\newblock \href {https://doi.org/10.1007/978-3-031-08740-0_10}
  {\path{doi:10.1007/978-3-031-08740-0_10}}.

\bibitem{FujiwaraChoicePrinciplesCharacterizing2025}
Makoto Fujiwara and Takako Nemoto.
\newblock Choice principles characterizing the difference between {{K\"onig}}'s
  lemma and weak {{K\"onig}}'s lemma in constructive reverse mathematics.
\newblock {\em Computability}, 14(1):30--37, feb 2025.
\newblock \href {https://doi.org/10.3233/COM-230478}
  {\path{doi:10.3233/COM-230478}}.

\bibitem{GarMiq23}
Samuel Gardelle and {\'E}tienne Miquey.
\newblock {Do CPS translations also translate realizers?}
\newblock In Timothy Bourke and Delphine Demange, editors, {\em {JFLA 2023 -
  34{\`e}mes Journ{\'e}es Francophones des Langages Applicatifs}}, pages
  134--151, Praz-sur-Arly, France, jan 2023.
\newblock URL: \url{https://hal.inria.fr/hal-03910311}.

\bibitem{Geoffroy18}
Guillaume Geoffroy.
\newblock Classical realizability as a classifier for nondeterminism.
\newblock In Anuj Dawar and Erich Gr{\"{a}}del, editors, {\em Proceedings of
  the 33rd Annual {ACM/IEEE} Symposium on Logic in Computer Science, {LICS}
  2018, Oxford, UK, July 09-12, 2018}, pages 462--471. {ACM}, 2018.
\newblock \href {https://doi.org/10.1145/3209108.3209140}
  {\path{doi:10.1145/3209108.3209140}}.

\bibitem{Goodman1978}
Nicolas~D. Goodman.
\newblock Relativized realizability in intuitionistic arithmetic of all finite
  types.
\newblock {\em Journal of Symbolic Logic}, 43(1):23–44, 1978.
\newblock \href {https://doi.org/10.2307/2271946} {\path{doi:10.2307/2271946}}.

\bibitem{Griffin90}
Timothy Griffin.
\newblock A formulae-as-type notion of control.
\newblock In {\em POPL '90}, New York, NY, USA, 1990. ACM.
\newblock \href {https://doi.org/10.1145/96709.96714}
  {\path{doi:10.1145/96709.96714}}.

\bibitem{Herbelin05}
Hugo Herbelin.
\newblock On the degeneracy of sigma-types in presence of computational
  classical logic.
\newblock In {\em Typed Lambda Calculi and Applications, 7th International
  Conference, {TLCA} 2005, Nara, Japan, April 21-23, 2005, Proceedings}, pages
  209--220, 2005.
\newblock \href {https://doi.org/10.1007/11417170_16}
  {\path{doi:10.1007/11417170_16}}.

\bibitem{Herbelin12}
Hugo Herbelin.
\newblock A constructive proof of dependent choice, compatible with classical
  logic.
\newblock In {\em Proceedings of the 27th Annual {IEEE} Symposium on Logic in
  Computer Science, {LICS} 2012, Dubrovnik, Croatia, June 25-28, 2012}, 2012.
\newblock \href {https://doi.org/10.1109/LICS.2012.47}
  {\path{doi:10.1109/LICS.2012.47}}.

\bibitem{HerIli25}
Hugo Herbelin and Danko Illik.
\newblock An analysis of the constructive content of henkins's proof of
  gödel's completeness theorem.
\newblock {\em The Journal of Symbolic Logic}, page 1–43, 2025.
\newblock \href {https://doi.org/10.1017/jsl.2025.10137}
  {\path{doi:10.1017/jsl.2025.10137}}.

\bibitem{HerKir24}
Marc Hermes and Dominik Kirst.
\newblock An analysis of tennenbaum's theorem in constructive type theory.
\newblock {\em Logical Methods in Computer Science}, Volume 20, Issue 1, Mar
  2024.
\newblock \href {https://doi.org/10.46298/lmcs-20(1:19)2024}
  {\path{doi:10.46298/lmcs-20(1:19)2024}}.

\bibitem{Ishihara92}
Hajime Ishihara.
\newblock Continuity properties in constructive mathematics.
\newblock {\em Journal of Symbolic Logic}, 57(2):557–565, 1992.
\newblock \href {https://doi.org/10.2307/2275292} {\path{doi:10.2307/2275292}}.

\bibitem{Ishihara06}
Hajime Ishihara.
\newblock Reverse mathematics in bishop’s constructive mathematics.
\newblock {\em Philosophia Scienti\ae}, 6:43--59, 2006.
\newblock \href {https://doi.org/10.4000/philosophiascientiae.406}
  {\path{doi:10.4000/philosophiascientiae.406}}.

\bibitem{JacobsCLTT}
B.~Jacobs.
\newblock {\em Categorical Logic and Type Theory}.
\newblock Number 141 in Studies in Logic and the Foundations of Mathematics.
  North Holland, Amsterdam, 1999.

\bibitem{KirZen25}
Dominik Kirst and Haoyi Zeng.
\newblock The blurred drinker paradox: Constructive reverse mathematics of the
  downward löwenheim-skolem theorem.
\newblock In {\em 2025 40th Annual ACM/IEEE Symposium on Logic in Computer
  Science (LICS)}, pages 926--940, 2025.
\newblock \href {https://doi.org/10.1109/LICS65433.2025.00073}
  {\path{doi:10.1109/LICS65433.2025.00073}}.

\bibitem{Kleene1953-KLERFA-3}
S.~C. Kleene.
\newblock Recursive functions and intuitionistic mathematics.
\newblock {\em Journal of Symbolic Logic}, 18(2):181--182, 1953.
\newblock \href {https://doi.org/10.2307/2268961} {\path{doi:10.2307/2268961}}.

\bibitem{Kleene1943}
Stephen~Cole Kleene.
\newblock Recursive predicates and quantifiers.
\newblock {\em Transactions of the American Mathematical Society}, 53:41--73,
  1943.
\newblock \href {https://doi.org/10.2307/2267986} {\path{doi:10.2307/2267986}}.

\bibitem{Kleene1965}
Stephen~Cole Kleene and Richard~Eugene Vesley.
\newblock {\em The Foundations of Intuitionistic Mathematics: Especially in
  Relation to Recursive Functions}.
\newblock North-Holland Pub. Co., Amsterdam, 1965.

\bibitem{Krivine04}
Jean-Louis Krivine.
\newblock A call-by-name lambda-calculus machine.
\newblock In {\em Higher Order and Symbolic Computation}, 2004.
\newblock \href {https://doi.org/10.1007/s10990-007-9018-9}
  {\path{doi:10.1007/s10990-007-9018-9}}.

\bibitem{Lawvere1963}
F.~William Lawvere.
\newblock Functorial semantics of algebraic theories.
\newblock {\em Proceedings of the National Academy of Sciences},
  50(5):869--872, 1963.
\newblock \href {https://doi.org/10.1073/pnas.50.5.869}
  {\path{doi:10.1073/pnas.50.5.869}}.

\bibitem{LubRat13}
Robert~S. Lubarsky and Michael Rathjen.
\newblock Realizability models separating various fan theorems.
\newblock In Paola Bonizzoni, Vasco Brattka, and Benedikt L{\"o}we, editors,
  {\em The Nature of Computation. Logic, Algorithms, Applications}, pages
  306--315, Berlin, Heidelberg, 2013. Springer Berlin Heidelberg.
\newblock \href {https://doi.org/10.1007/978-3-642-39053-1_35}
  {\path{doi:10.1007/978-3-642-39053-1_35}}.

\bibitem{Miquel11}
Alexandre Miquel.
\newblock Existential witness extraction in classical realizability and via a
  negative translation.
\newblock {\em Logical Methods in Computer Science}, 7(2), 2011.
\newblock \href {https://doi.org/10.2168/LMCS-7(2:2)2011}
  {\path{doi:10.2168/LMCS-7(2:2)2011}}.

\bibitem{Miquel20}
Alexandre Miquel.
\newblock Implicative algebras: a new foundation for realizability and forcing.
\newblock {\em Mathematical Structures in Computer Science}, 30(5), 2020.
\newblock \href {https://doi.org/10.1017/S0960129520000079}
  {\path{doi:10.1017/S0960129520000079}}.

\bibitem{Miquey18a}
{\'E}tienne Miquey.
\newblock A sequent calculus with dependent types for classical arithmetic.
\newblock In {\em LICS 2018}. ACM, 2018.
\newblock \href {https://doi.org/10.1145/3209108.3209199}
  {\path{doi:10.1145/3209108.3209199}}.

\bibitem{Simpson09}
Stephen~G. Simpson.
\newblock {\em Subsystems of second order arithmetic}.
\newblock Perspectives in mathematical logic. Springer, 2 edition, 1999.
\newblock \href {https://doi.org/10.1017/CBO9780511581007}
  {\path{doi:10.1017/CBO9780511581007}}.

\bibitem{TroelstraVanDalen}
A.S. Troelstra and D.~{van Dalen}.
\newblock {\em Constructivism in Mathematics: An Introduction}, volume 121 of
  {\em Studies in Logic and the Foundations of Mathematics}.
\newblock Elsevier, 1988.
\newblock \href {https://doi.org/10.1016/S0049-237X(09)70529-4}
  {\path{doi:10.1016/S0049-237X(09)70529-4}}.

\bibitem{VanAttenVanDalen2002}
Mark van Atten and Dirk van Dalen.
\newblock Arguments for the continuity principle.
\newblock {\em Bulletin of Symbolic Logic}, 8(3):329–347, 2002.
\newblock \href {https://doi.org/10.2178/bsl/1182353892}
  {\path{doi:10.2178/bsl/1182353892}}.

\bibitem{vanOosten11PCAFun}
Jaap van Oosten.
\newblock {Partial Combinatory Algebras of Functions}.
\newblock {\em Notre Dame Journal of Formal Logic}, 52(4):431 -- 448, 2011.
\newblock \href {https://doi.org/10.1215/00294527-1499381}
  {\path{doi:10.1215/00294527-1499381}}.

\bibitem{VeldmanBrouwer2022}
Wim Veldman.
\newblock On some of brouwer's axioms.
\newblock {\em The Bulletin of Symbolic Logic}, 31(1):pp. 1--52, 2025.
\newblock \href {https://doi.org/10.1017/bsl.2024.52}
  {\path{doi:10.1017/bsl.2024.52}}.

\end{thebibliography}

\end{document}